\documentclass[10pt,a4paper]{article}
\ifdefined\pdfgentounicode
  \IfFileExists{glyphtounicode.tex}{\input{glyphtounicode.tex}\pdfgentounicode=1}{}
\fi
\usepackage[margin=27mm,top=24mm,bottom=25mm,footskip=12mm]{geometry}
\usepackage[T1]{fontenc}
\usepackage{lmodern}
\usepackage{amsmath,amssymb,amsthm}
\usepackage{mathpazo}
\usepackage{microtype,needspace,etoolbox,booktabs}
\usepackage{titlesec,xcolor}
\usepackage[nobreak]{cite}
\definecolor{ink}{HTML}{192F44}
\definecolor{link}{HTML}{155C72}
\usepackage[colorlinks=true,allcolors=link,bookmarksnumbered=true]{hyperref}
\usepackage{bookmark}
\titleformat{\section}{\Large\sffamily\bfseries\color{ink}}{\thesection}{0.65em}{}
\titleformat{\subsection}{\large\sffamily\bfseries\color{ink}}{\thesubsection}{0.65em}{}
\titlespacing*{\section}{0pt}{2.6ex plus .6ex minus .2ex}{1.15ex}
\titlespacing*{\subsection}{0pt}{2.25ex plus .5ex minus .2ex}{1ex}
\AtBeginDocument{%
  \setlength{\abovedisplayskip}{9pt plus 2pt minus 2pt}%
  \setlength{\belowdisplayskip}{9pt plus 2pt minus 2pt}%
  \setlength{\abovedisplayshortskip}{3pt plus 2pt}%
  \setlength{\belowdisplayshortskip}{6pt plus 2pt minus 2pt}%
}
\allowdisplaybreaks[1]

\newtheorem{theorem}{Theorem}
\newtheorem{proposition}{Proposition}
\newtheorem{lemma}{Lemma}

\theoremstyle{definition}
\newtheorem{example}{Example}
\theoremstyle{plain}
\newcommand{\Tr}{\operatorname{Tr}}
\newcommand{\cN}{\mathcal N}
\hypersetup{pdfauthor={Chunhe Xiong, Sunho Kim, Hongyin Zhao, and Shao-Ming Fei},pdftitle={A single-use criterion for positive quantum capacity in discrete quantum convolution with pure environments}}

\hypersetup{pdfkeywords={quantum capacity, discrete quantum convolution, magic states, coherent information}}
\BeforeBeginEnvironment{theorem}{\Needspace{11\baselineskip}}
\BeforeBeginEnvironment{corollary}{\Needspace{6\baselineskip}}
\BeforeBeginEnvironment{lemma}{\Needspace{6\baselineskip}}
\BeforeBeginEnvironment{proposition}{\Needspace{6\baselineskip}}
\BeforeBeginEnvironment{example}{\Needspace{6\baselineskip}}

\begin{document}
\begin{center}
{\sffamily\bfseries\fontsize{17.5}{20.5}\selectfont\color{ink}
A single-use criterion for positive quantum capacity\\[2pt]
in discrete quantum convolution with pure environments\par}
\vspace{10pt}
{\large Chunhe Xiong$^{1,*}$, Sunho Kim$^{2}$, Hongyin Zhao$^{1}$ and Shao-Ming Fei$^{3,*}$\par}
\vspace{6pt}
{\small
$^{1}$School of Mathematics and Statistics, Central South University, Changsha 410083, China\\
$^{2}$School of Mathematical Sciences, Harbin Engineering University, Harbin 150001, China\\
$^{3}$School of Mathematical Sciences, Capital Normal University, Beijing 100048, China\par}
\vspace{4pt}
{\small $^{*}$Corresponding authors\quad
\href{mailto:xiongchunhe@csu.edu.cn}{xiongchunhe@csu.edu.cn}\quad
\href{mailto:feishm@cnu.edu.cn}{feishm@cnu.edu.cn}\par}
\end{center}

\begingroup
\setlength{\leftmargini}{1.4em}
\begin{abstract}
\noindent
We prove that a discrete quantum convolution channel with a pure
environment has positive quantum capacity if and only if some input
gives positive coherent information in a single use. We allow any number
of qudits of odd prime dimension coupled pairwise by the same invertible
matrix with no zero entries. Bu and Jaffe showed that quantum communication
through a nontrivial discrete beam splitter requires a magic environment.
For unbalanced couplings, we show that magic is also sufficient.
For balanced couplings, the capacity vanishes exactly when the environment
is invariant under inversion about a point in discrete phase space.
We then investigate how much quantum communication can be restored
by varying only the relative phase between two equally populated levels
of a single environment qudit. For a balanced coupling, almost every
phase restores transmission, yet the best achievable rate scales as
the inverse cube of the dimension. Throughout this family, the maximum
single-use coherent information is within a universal factor of capacity.
\end{abstract}
\endgroup

\section{Introduction}

Positive coherent information~\cite{SN} in a single use of a quantum
channel guarantees positive quantum capacity~\cite{Lloyd,Shor,Devetak,Wilde}.
Several sufficient criteria for positive capacity exploit this
fact~\cite{Siddhu,Singh,Generic}. Yet a channel can have positive
quantum capacity even when its single-use coherent information
is nonpositive for every input.
Detecting positive capacity through coherent information can
require arbitrarily many channel uses~\cite{Cubitt}, even for
qubit depolarizing channels~\cite{Bhalerao}.
\emph{When does single-use coherent information provide a complete
criterion for positive quantum capacity?}

Discrete quantum convolution~\cite{BGJ,Gauss,BGJRuzsa} provides a
setting in which this question can be studied through the properties
of the environment. A signal interacts with a fixed environment,
and the receiver retains one of the two outputs. Bu and Jaffe~\cite{BJ}
showed that quantum communication through a nontrivial discrete beam
splitter requires a magic environment, a state outside the convex hull
of stabilizer states~\cite{Veitch}. They exhibited pure magic states
that enable transmission, but also showed that inversion symmetry
can force zero capacity for a balanced beam splitter even when the
environment is a pure magic state. A similar obstruction occurs
for bosonic beam splitters~\cite{Lami}.

Sun and Jin~\cite{SunJin} extended these constructions.
Sun, Jin, and Jin~\cite{SunJinJin} identified symmetries of single-use
coherent information and families of channels for which its maximum
vanishes.
Other work bounded quantum and private capacities in terms of
environmental magic~\cite{Private,Transport}.
For a single environment qudit supported on two levels,
Ref.~\cite[Theorem~10]{XiongCoupling} characterized capacity positivity
for unbalanced couplings. Its result for balanced couplings assumes
real coherence (see Sec.~\ref{sec:couplings} for the coupling definitions).
For general pure environments, a basic question remains.
\emph{For a fixed coupling, which pure environments permit quantum
communication, and can single-use coherent information always
decide this?}

We answer both questions for fully nonzero couplings and any
number of qudits of odd prime dimension
(Theorem~\ref{thm:splitter}).
Single-use coherent information determines whether the quantum
capacity is positive. For unbalanced couplings, a pure environment
permits transmission if and only if it is a magic state.
For balanced couplings, transmission is possible if and only if
the environment has no inversion center in discrete phase space.
In both cases, whenever the capacity vanishes, a fixed unitary
maps the discarded output to the receiver's output for every input.
For balanced couplings, an inversion center was already known to
imply zero capacity~\cite{Private}. The main difficulty is to prove
that this symmetry is also necessary.
Our proof uses the fact that inverting the input reverses the
sign of coherent information. Thus, if no input gives positive
coherent information, the two output entropies agree for every
input. We show that finitely many terms in their expansions
about the maximally mixed input already suffice to recover
an inversion center.

\Needspace{6\baselineskip}
A single-use criterion settles whether transmission is possible,
but leaves open how closely the maximum single-use coherent information
approximates the capacity. We address this question for a balanced
coupling by varying only the relative phase between two equally
populated levels of a single environment qudit. Almost every phase
breaks the inversion symmetry and restores transmission.
How much communication can this restore?
We show that even the best achievable rate scales as the inverse
cube of the dimension. At every phase, the single-use bound is tight
up to a universal factor (Theorem~\ref{thm:rate}).
To control the gain from joint coding, we express the output entropy
difference in the presence of an arbitrary reference system as an
average of classical entropy differences.

\Needspace{9\baselineskip}

\section{The channel and its environment}\label{sec:model}

\subsection{Couplings and the two outputs}\label{sec:couplings}

Let $d$ be an odd prime, $n\ge1$, and $D=d^n$. The signal $A$ and
the environment each consist of $n$ qudits with computational basis
$\{|x\rangle:x\in\mathbb F_d^n\}$. For an invertible matrix
$G=(g_{ij})_{i,j=0,1}$ over $\mathbb F_d$, the coupling of Bu, Gu,
and Jaffe~\cite{BGJ,Gauss} acts on each pair of coordinates by
\begin{equation}
 U_G|x,j\rangle=|ax+bj,cx+ej\rangle,\qquad
 \begin{pmatrix}a&b\\c&e\end{pmatrix}=(G^{-1})^{\mathsf T}.
 \label{eq:full-mixing}
\end{equation}
We assume throughout that $G$ has no zero entries, or equivalently
$abce\ne0$. We call such couplings \emph{fully nonzero}~\cite{XiongCoupling}
(positive in Ref.~\cite{Gauss}).

The receiver keeps the first output $B$ and discards the second, $E$.
For input $\rho$ and environment $\sigma$, the two channels are
\begin{equation}
 \cN_B(\rho)=\Tr_E[U_G(\rho\otimes\sigma)U_G^\dagger],\qquad
 \cN_E(\rho)=\Tr_B[U_G(\rho\otimes\sigma)U_G^\dagger].
 \label{eq:channel}
\end{equation}
One use acts on all $n$ qudits. For $m$ uses the environment is
$\sigma^{\otimes m}$, while the sender may entangle the $m$ inputs.
For pure environments we write $\sigma=\psi=|\psi\rangle\langle\psi|$.

The discrete beam splitter of Bu and Jaffe~\cite{BJ} has
$G=\left(\begin{smallmatrix}s&t\\-t&s\end{smallmatrix}\right)
=(G^{-1})^{\mathsf T}$ and acts as
\begin{equation}
 U_{s,t}|x,j\rangle=|sx+tj,-tx+sj\rangle,\qquad
 s^2+t^2=1,\quad st\ne0.
 \label{eq:splitter}
\end{equation}
The convention in Refs.~\cite{BGJ,Gauss} inverts the second output.

\smallskip
\noindent\emph{Keeping the environment fixed.}
Rescaling the signal or either output by $V_\lambda|x\rangle=|\lambda x\rangle$,
$\lambda\ne0$, preserves capacities. Under these rescalings the classes
are indexed by the cross-ratio~\cite{XiongCoupling}
\begin{equation}
 r=\frac{g_{00}g_{11}}{g_{01}g_{10}}
   =\frac{ae}{bc}\in\mathbb F_d\setminus\{0,1\}.
 \label{eq:full-ratio}
\end{equation}
Indeed, $U_G|(b/a)x,j\rangle=|b(x+j),(bc/a)(x+rj)\rangle$.
Applying $V_{1/b}$ and $V_{a/(bc)}$ to the two outputs gives
\begin{equation}
 U_r|x,j\rangle=|x+j,x+rj\rangle .
 \label{eq:normal}
\end{equation}
This leaves $d-2$ couplings to consider for the same environment.
For inputs and environments diagonal in the computational basis,
the receiver sees the same classical convolution for every $r$.
The couplings differ in their action on coherences.

For a beam splitter, $r=-s^2/t^2$, so $s^2=t^2$ exactly when $r=-1$.
We call a fully nonzero coupling \emph{balanced} if $r=-1$ and
\emph{unbalanced} otherwise. A class contains a beam splitter precisely
when $t^2=1/(1-r)$ and $s^2=-r/(1-r)$ are solvable in the field.
The balanced coupling $U_{-1}$ exists for every odd prime $d$, even at
$d=3$ where no such splitter exists.

\subsection{Weyl operators, stabilizer states, and inversion}\label{sec:weyls}

Let $\omega=e^{2\pi i/d}$, $X|j\rangle=|j+1\rangle$, and
$Z|j\rangle=\omega^j|j\rangle$ for $j\in\mathbb F_d$.
We use the Weyl operators~\cite{BGJ,Gauss}
\begin{equation}
 w(p,q)=\omega^{-pq/2}Z^pX^q,\qquad p,q\in\mathbb F_d,
 \label{eq:main-weyl}
\end{equation}
where $1/2$ denotes the inverse of $2$ in $\mathbb F_d$.
For $n$ qudits, put $w(z)=w(p,q)=\bigotimes_{i=1}^n w(p_i,q_i)$
for $z=(p,q)$ in the phase space $V=\mathbb F_d^n\times\mathbb F_d^n$.
With $[z,z']=p\cdot q'-q\cdot p'$, the relation $ZX=\omega XZ$ gives
\begin{equation}
 w(z)w(z')=\omega^{[z,z']/2}w(z+z').
 \label{eq:weyl-product-reader}
\end{equation}
In particular, $w(z)^\dagger=w(-z)$, and $w(z)$ commutes with $w(z')$
exactly when $[z,z']=0$. By orthogonality,
$\Tr[w(z)^\dagger w(z')]=D\delta_{z,z'}$. Thus the characteristic
function of $\rho$ determines its Weyl expansion,
\begin{equation}
 \chi_\rho(z)=\Tr[\rho w(-z)],\qquad
 \rho=\frac1D\sum_{z\in V}\chi_\rho(z)w(z).
 \label{eq:char-reader}
\end{equation}
In particular, $\chi_\rho(-z)=\overline{\chi_\rho(z)}$ and
$\sum_z|\chi_\rho(z)|^2=D\Tr(\rho^2)$.

A pure \emph{stabilizer state} is a common eigenstate of $n$ commuting
Weyl operators with independent labels~\cite{Gottesman,Hostens,Gross}.
A state outside the convex hull of pure stabilizer states is
\emph{magic}~\cite{Veitch}. For a pure state $\psi$, define
\[
 K_\psi=\{z\in V:|\chi_\psi(z)|=1\}
       =\{z\in V:w(z)\psi w(z)^\dagger=\psi\}.
\]
These are precisely the labels for which $|\psi\rangle$ is an
eigenvector of $w(z)$. By Eq.~\eqref{eq:weyl-product-reader},
$K_\psi$ is closed under addition and hence is a subspace over the
prime field. Applying $w(z)w(z')=\omega^{[z,z']}w(z')w(z)$ to their
common eigenvector gives $[z,z']=0$ for $z,z'\in K_\psi$.
Thus $K_\psi$ is isotropic, so $\dim K_\psi\le n$. Equality holds
exactly for stabilizer states, in which case $K_\psi$ is Lagrangian.

Let $\Pi|j\rangle=|-j\rangle$ for $j\in\mathbb F_d^n$.
Since $\Pi w(z)\Pi=w(-z)$, inversion about $c\in V$ is the Hermitian
unitary $A(c)=w(c)\Pi w(c)^\dagger=w(2c)\Pi$.
We call $c$ an \emph{inversion center} of $\sigma$ if
$A(c)\sigma A(c)=\sigma$~\cite{Gross,BJ}. For a pure state this means
$A(c)|\psi\rangle=\pm|\psi\rangle$.
Using $A(c)w(z)A(c)=\omega^{[-2c,z]}w(-z)$ and comparing Weyl
coefficients gives the equivalent phase condition
\begin{equation}
 \chi_\sigma(-z)=\omega^{[-2c,z]}\chi_\sigma(z)
 \qquad(z\in V).
 \label{eq:center-character}
\end{equation}

\subsection{Quantum and private communication}

We use the entropy $S(\rho)=-\Tr(\rho\log_2\rho)$ with $0\log_2 0=0$
and write $S(B)$ for the entropy of the marginal on $B$.
For a channel $\cN$ with complement $\cN^c$, the coherent information
is $I_c(\rho,\cN)=S(\cN(\rho))-S(\cN^c(\rho))$~\cite{SN}.
In Eq.~\eqref{eq:channel}, $E$ is the complementary output for a pure
environment. For a mixed environment the complement also includes a
register purifying $\sigma$.

Write $Q^{(1)}(\cN)=\max_\rho I_c(\rho,\cN)$. This maximum is
nonnegative since pure inputs give zero coherent information.
The quantum coding theorem~\cite{Lloyd,Shor,Devetak,Wilde} gives the
unassisted quantum capacity in qubits per use,
\begin{equation}
 Q(\cN)=\sup_{m\ge1}\frac{Q^{(1)}(\cN^{\otimes m})}{m}
 \ge Q^{(1)}(\cN)\ge0.
 \label{eq:regularized-ic-reader}
\end{equation}
A single input can thus certify an asymptotic rate, although achieving it
generally requires coding across many uses.
The private capacity $P$ is the supremum of reliable classical rates
in bits per use with vanishing information leakage to the complementary
output. It satisfies $P\ge Q$~\cite{Devetak,Wilde}.

A channel is \emph{degradable} if its output can simulate the
complementary output by a channel, and \emph{antidegradable} if the
reverse simulation is possible. In the latter case $P=Q=0$.
A channel is \emph{selfcomplementary}~\cite{SRZ} if a fixed unitary
relates the two outputs for every input. It then has both properties.

\Needspace{17\baselineskip}
\section{When is the quantum capacity positive?}\label{sec:splitter}

\begin{theorem}[Single-use criterion]\label{thm:splitter}
Let $\cN_B$ be induced by a fully nonzero coupling of cross-ratio $r$
and a pure $n$-qudit environment $\psi$. Then
\begin{equation}
 Q^{(1)}(\cN_B)>0\ \Longleftrightarrow\
 Q(\cN_B)>0\ \Longleftrightarrow\ P(\cN_B)>0 .
 \label{eq:positive}
\end{equation}
\begin{enumerate}
\item[(i)] If $r\ne-1$, then $Q(\cN_B)>0$ if and only if $\psi$ is magic.
\item[(ii)] If $r=-1$, then $Q(\cN_B)>0$ if and only if $\psi$ has no
inversion center.
\end{enumerate}
If $Q(\cN_B)=0$, the channel is selfcomplementary. If $Q(\cN_B)>0$,
every neighborhood of $I/D$ contains an input with positive coherent
information.
\end{theorem}

Thus joint coding cannot enable transmission when no input gives
positive coherent information in one use. Computing the rate when it
is positive may still require regularization.

Exchanging the outputs replaces $r$ by $r^{-1}$ and preserves the
criterion. Whenever transmission is possible, both channels therefore
have positive quantum capacity and neither is degradable. The inputs
witnessing positivity must differ since
$I_c(\rho,\cN_E)=-I_c(\rho,\cN_B)$.

To prove the theorem we either find a fixed unitary relating the
outputs or perturb $I/D$ to make $S(B)-S(E)$ positive.
For unbalanced couplings the quadratic or cubic term suffices.
For balanced couplings we show that agreement of the output entropies
through a finite order forces an inversion center.

\subsection{Comparing the two outputs in the Weyl basis}

The basis changes in Sec.~\ref{sec:couplings} preserve $Q^{(1)}$
and selfcomplementarity, so we work with $U_r$. An input $\rho$
for $U_r$ corresponds to $V_{b/a}\rho V_{b/a}^\dagger$ for $U_G$.

For $p,q,u,v\in\mathbb F_d^n$, put $\eta=(u-p)/(r-1)$.
The Weyl transformation law~\cite{Gauss} gives
\begin{equation}
 U_r[w(p,q)\otimes w(u,v)]U_r^\dagger
 =w(p-\eta,q+v)\otimes w(\eta,q+rv).
 \label{eq:joint}
\end{equation}
Indeed, $w(p,q)|x-q/2\rangle=\omega^{p\cdot x}|x+q/2\rangle$.
Under Eq.~\eqref{eq:normal}, the shifts $q,v$ become $q+v,q+rv$,
while the phase labels follow from
\[
 p\cdot x+u\cdot j=(p-\eta)\cdot(x+j)+\eta\cdot(x+rj).
\]

Write $\chi=\chi_\psi$ and expand $\psi$ by Eq.~\eqref{eq:char-reader}.
Only the identity on the traced system survives. Tracing out $E$
requires $\eta=0$ and $q+rv=0$, hence $(u,v)=(p,-q/r)$.
Tracing out $B$ requires $p-\eta=0$ and $q+v=0$, hence $(u,v)=(rp,-q)$.
In both cases $\Tr I=D$ cancels the factor $1/D$, giving
\begin{equation}
 \begin{aligned}
 \cN_B(w(p,q))&=\chi(p,-q/r)w(p,(1-r^{-1})q),\\
 \cN_E(w(p,q))&=\chi(rp,-q)w(p,(1-r)q).
 \end{aligned}
 \label{eq:full-labels}
\end{equation}
To compare the two coefficients at the same input, relabel the
basis by replacing $q$ with $-rq$. Equation~\eqref{eq:full-labels} becomes
\begin{equation}
 \begin{aligned}
 \cN_B(w(p,-rq))&=\chi(p,q)w(p,(1-r)q),\\
 \cN_E(w(p,-rq))&=\chi(rp,rq)w(p,r(r-1)q).
 \end{aligned}
 \label{eq:scalar-probes}
\end{equation}
Thus the same input probes $\chi(z)$ and $\chi(rz)$, where $z=(p,q)$.
Taking $z=0$ shows that both channels are unital.

\begin{example}[An equal superposition with an unbalanced coupling]
\label{ex:one-weyl-direction}
Let $n=1$, $r\ne-1$, and $|\psi\rangle=(|0\rangle+|1\rangle)/\sqrt2$.
Bu and Jaffe~\cite{BJ} used this state for unbalanced beam splitters.
The construction of Sun and Jin~\cite{SunJin} gives at least half a
qubit per use for every unbalanced coupling~\cite{XiongCoupling}.
Here we detect positivity arbitrarily close to $I/d$.

For $q\ne0$, the overlap $\chi(0,q)=\langle\psi|X^{-q}|\psi\rangle$
is $1/2$ for $q=\pm1$ and zero otherwise. Since $r\ne\pm1$,
setting $(p,q)=(0,1/r)$ in Eq.~\eqref{eq:scalar-probes} gives
\[
 \cN_B(X^{-1})=0,\qquad \cN_E(X^{-1})=\tfrac12X^{r-1}.
\]
Thus $\rho_\epsilon=[I+\epsilon(X+X^{-1})]/d$ is a state for
$0<\epsilon<1/2$ and leaves only $B$ maximally mixed.
It follows that $I_c(\rho_\epsilon,\cN_B)>0$.
\end{example}

\subsection{Entropy expansion near the maximally mixed input}

In general both output entropies may decrease under a perturbation
of $I/D$. Positive coherent information requires only that the entropy
of $E$ decrease more than that of $B$.

For traceless Hermitian $H$, put $\rho_\epsilon=(I+\epsilon H)/D$,
$Y_j=\cN_j(H)$, and $\delta_j=\log_2D-S(\cN_j(\rho_\epsilon))$ for
$j=B,E$. Then $I_c(\rho_\epsilon,\cN_B)=\delta_E-\delta_B$.
By positivity and unitality, $\|Y_j\|_\infty\le\|H\|_\infty$.
For real $\epsilon$ with $|\epsilon|\|H\|_\infty<1$, expand
$(1+x)\ln(1+x)=x+\sum_{k\ge2}(-x)^k/[k(k-1)]$ on the eigenvalues of
$\epsilon Y_j$. Since $\cN_j(\rho_\epsilon)=(I+\epsilon Y_j)/D$
and $\Tr Y_j=0$, the normalized trace $\tau(M)=\Tr(M)/D$ gives
\begin{equation}
 \delta_j
 =\frac{\tau[(I+\epsilon Y_j)\ln(I+\epsilon Y_j)]}{\ln 2}
 =\frac1{\ln 2}\sum_{k\ge2}
   \frac{(-\epsilon)^k}{k(k-1)}\tau(Y_j^k).
 \label{eq:scalar-entropy}
\end{equation}
Writing $\Delta_k=\tau(Y_E^k)-\tau(Y_B^k)$, we obtain
\begin{equation}
 (\ln 2)I_c(\rho_\epsilon,\cN_B)
 =\frac{\epsilon^2}{2}\Delta_2-\frac{\epsilon^3}{6}\Delta_3
 +O(\epsilon^4).
 \label{eq:ic-moment-comparison}
\end{equation}
Thus $\Delta_2>0$ suffices for positivity, in agreement with the
full-rank second-order criterion of Wu, Ma, and Fullwood~\cite{WuMa}.

To find such a direction, expand $H=\sum_{z=(p,q)}h_z w(p,-rq)$,
where $h_0=0$ and $h_{-z}=\overline{h_z}$. Both output label maps in
Eq.~\eqref{eq:scalar-probes} are invertible, so Weyl orthogonality gives
\begin{equation}
 \Delta_2=\sum_{z\in V}|h_z|^2
 \bigl(|\chi(rz)|^2-|\chi(z)|^2\bigr).
 \label{eq:dbs-special-outputs}
\end{equation}
The quadratic term sees only the moduli of the Weyl coefficients.
If it vanishes for every $H$, it suffices to find a direction with
$\Delta_3\ne0$, since replacing $H$ by $-H$ reverses its sign.

\subsection{Unbalanced couplings \texorpdfstring{($r\ne-1$)}{(r not equal to -1)}}
\label{sec:unbal}

\begin{proof}[Proof of Theorem~\ref{thm:splitter}(i)]
\emph{Stabilizer environments.}
For a pure stabilizer environment, $\cN_B$ is entanglement
breaking~\cite{XiongCoupling,HSR}. To prove selfcomplementarity,
we show that both outputs record the outcome of the same measurement
in orthonormal bases~\cite[Corollary~3 and Theorem~4(i)]{Transport}.
This argument also applies to balanced couplings.

By Sec.~\ref{sec:weyls}, $L=K_\psi$ is Lagrangian. Since
$|\chi|=1$ on the $D$ points of $L$ and $\sum_z|\chi(z)|^2=D$,
$\chi$ vanishes off $L$. As $rL=L$, the coefficients in
Eq.~\eqref{eq:scalar-probes} both have modulus one on $L$ and
vanish elsewhere.

The $D$ input operators $w(p,-rq)$ with $(p,q)\in L$ commute,
since their symplectic products are $-r$ times those on $L$.
They form an orthogonal basis for the operators diagonal in a
common eigenbasis $\{|e_i\rangle\}$. Each channel sends these
operators to distinct Weyl operators up to phases. Thus both
channels preserve the Hilbert--Schmidt inner product on this
diagonal subspace and annihilate its orthogonal complement.
In particular, for $P_i=|e_i\rangle\langle e_i|$ and $j=B,E$,
we have $\Tr[\cN_j(P_i)\cN_j(P_k)]=\delta_{ik}$. The outputs
of the $P_i$ are therefore pure and pairwise orthogonal at each
port. Writing $\rho_{ii}=\langle e_i|\rho|e_i\rangle$, we obtain
\[
 \cN_B(\rho)=\sum_i\rho_{ii}|b_i\rangle\langle b_i|,\qquad
 \cN_E(\rho)=\sum_i\rho_{ii}|g_i\rangle\langle g_i|
\]
for orthonormal bases $\{|b_i\rangle\}$ and $\{|g_i\rangle\}$.
The unitary $W|g_i\rangle=|b_i\rangle$ maps the second output to
the first for every input, proving selfcomplementarity and $P=Q=0$.

\smallskip
\noindent\emph{Magic environments and the quadratic term.}
Suppose now that $\psi$ is a pure magic state. If $|\chi(rz)|$
and $|\chi(z)|$ differ anywhere, then $|\chi(rz)|>|\chi(z)|$
for some $z=(p,q)$, since $z\mapsto rz$ permutes $V$.
As in Example~\ref{ex:one-weyl-direction}, take
$H=w(p,-rq)+w(p,-rq)^\dagger$. This operator is traceless
since $z\ne0$. The labels $\pm z$ contribute equally in
Eq.~\eqref{eq:dbs-special-outputs}, so
$\Delta_2=2(|\chi(rz)|^2-|\chi(z)|^2)>0$.
Equation~\eqref{eq:ic-moment-comparison} gives positive coherent
information for all sufficiently small nonzero $\epsilon$.

\Needspace{11\baselineskip}
\smallskip
\noindent\emph{When the quadratic term vanishes.}
It remains to consider $|\chi(rz)|=|\chi(z)|$ for all $z\in V$,
as occurs for the cubic phase state in Appendix~\ref{app:scalar}.
Now $\Delta_2=0$ for every perturbation, but the third moments
also depend on the phases acquired when multiplying Weyl operators.
By Eq.~\eqref{eq:weyl-product-reader}, only triples whose labels
sum to zero contribute to the trace, and
$w(x)w(y)w(-x-y)=\omega^{[x,y]/2}I$.

For $z_i=(p_i,q_i)$, the output labels in Eq.~\eqref{eq:scalar-probes}
have symplectic products
\[
 \begin{aligned}
 {}[(p_1,(1-r)q_1),(p_2,(1-r)q_2)]&=(1-r)[z_1,z_2],\\
 {}[(p_1,r(r-1)q_1),(p_2,r(r-1)q_2)]&=-r(1-r)[z_1,z_2].
 \end{aligned}
\]
For $[z_1,z_2]\ne0$, these products are neither equal nor
opposite, since $r\ne\pm1$. To exploit the resulting phase difference we
need a zero-sum triple whose coefficients survive at both outputs.

\smallskip
\noindent\emph{Finding a triple.}
We seek $x,y\in V$ with
\[
 [x,y]\ne0,\qquad \chi(x)\chi(y)\chi(-x-y)\ne0.
\]
By the assumption on the moduli, the product remains nonzero
after multiplying all three labels by $r$.
Since $\psi$ is magic, $|K_\psi|<D$ by Sec.~\ref{sec:weyls}.
Thus $\sum_z|\chi(z)|^2=D$ implies that some $x$ satisfies
$0<|\chi(x)|<1$.

To obtain the two remaining factors, use $\psi^2=\psi$ and
expand the second copy of $\psi$ in the Weyl basis. This gives
\[
 0\ne\chi(-x)=\Tr[\psi^2 w(x)]
 =\frac1D\sum_y\omega^{[y,x]/2}\chi(y)\chi(-x-y).
\]
A nonzero summand need not satisfy $[x,y]\ne0$. For instance,
$y=0$ always contributes. To remove all commuting terms,
conjugate the second copy of $\psi$ by $w(-x)$ and subtract
the original expression. Since
$w(-x)w(y)w(x)=\omega^{-[x,y]}w(y)$, the difference is
\[
 \begin{aligned}
 T&=\Tr\!\left[\psi\bigl(w(-x)\psi w(x)-\psi\bigr)w(x)\right]\\
  &=\frac1D\sum_y(\omega^{-[x,y]}-1)
        \omega^{[y,x]/2}\chi(y)\chi(-x-y).
 \end{aligned}
\]
Purity gives $\psi w(-x)\psi=\chi(x)\psi$, so
\[
 T=\Tr[\psi w(-x)\psi w(2x)]-\Tr[\psi^2 w(x)]
   =\chi(x)\chi(-2x)-\chi(-x).
\]
Since $x\notin K_\psi$ and $2$ is invertible, $2x\notin K_\psi$.
Thus $|\chi(x)\chi(-2x)|<|\chi(-x)|$ and $T\ne0$.
Any nonzero summand in the expansion of $T$ supplies the desired $y$.

\smallskip
\noindent\emph{Constructing the perturbation.}
Set $z_1=x$, $z_2=y$, $z_3=-x-y$ and write $z_i=(p_i,q_i)$.
We leave one phase free to control the sign of the cubic term.
Take $H=F+F^\dagger$, where
\[
 F=w(p_1,-rq_1)+w(p_2,-rq_2)+\zeta\,w(p_3,-rq_3),\qquad |\zeta|=1.
\]
All three labels are nonzero, so $\Tr H=0$, and $\|H\|_\infty\le6$
ensures that $\rho_\epsilon$ is a state for $0<\epsilon<1/6$.

The output label maps in Eq.~\eqref{eq:scalar-probes} are linear
and invertible. Thus it suffices to count zero-sum triples from
$\{\pm z_1,\pm z_2,\pm z_3\}$. Let $m_i$ count the occurrences of
$z_i$ minus those of $-z_i$ in such a triple. Then
$(m_1-m_3)z_1+(m_2-m_3)z_2=0$. Since $[z_1,z_2]\ne0$, the labels
$z_1,z_2$ are independent, so all $m_i$ agree modulo $d$.
Here $r\ne0,\pm1$ implies $d\ge5$, hence
$|m_i-m_j|\le\sum_k|m_k|\le3<d$. The counts agree as integers.
They cannot all vanish, since three factors cannot cancel in pairs.
The only possibilities are therefore permutations of $(z_1,z_2,z_3)$
and of $(-z_1,-z_2,-z_3)$.

\Needspace{16\baselineskip}
\smallskip
\noindent\emph{Choosing the sign of the cubic term.}
For output labels $y_1+y_2+y_3=0$ with $u=[y_1,y_2]$, the three
cyclic orders give the phase $\omega^{u/2}$ and the three reverse
orders give $\omega^{-u/2}$. Their sum is $3g_d(u)$, where
$g_d(u)=\omega^{u/2}+\omega^{-u/2}$. For our triple,
$u=\kappa=(1-r)[z_1,z_2]$ at $B$ and $u=-r\kappa$ at $E$.
Write $C_m=\prod_{i=1}^3\chi(mz_i)$ for $m=1,r$.
The products of the three coefficients are $\zeta C_1$ and
$\zeta C_r$, respectively. The negative triple contributes the
complex conjugate at each output, giving
\[
 \tau(Y_B^3)=6\operatorname{Re}[\zeta C_1\,g_d(\kappa)],\qquad
 \tau(Y_E^3)=6\operatorname{Re}[\zeta C_r\,g_d(-r\kappa)].
\]
By construction $|C_r|=|C_1|>0$. On the other hand,
$|g_d(u)|^2=2+2\cos(2\pi u/d)$, so $|g_d(u)|=|g_d(v)|$ only for
$u=\pm v$ in $\mathbb F_d$. Since $\kappa\ne0$ and $r\ne\pm1$,
$|g_d(-r\kappa)|\ne|g_d(\kappa)|$. Hence
\[
 \Gamma=C_r\,g_d(-r\kappa)-C_1\,g_d(\kappa)\ne0,\qquad
 \Delta_3=6\operatorname{Re}(\zeta\Gamma).
\]
Taking $\zeta=-\overline\Gamma/|\Gamma|$ gives
$\Delta_3=-6|\Gamma|$. As $\Delta_2=0$,
Eq.~\eqref{eq:ic-moment-comparison} yields
\begin{equation}
 I_c(\rho_\epsilon,\cN_B)
 =\frac{\epsilon^3}{\ln2}|\Gamma|+O(\epsilon^4)>0
 \label{eq:scalar-third}
\end{equation}
for all sufficiently small $\epsilon>0$.
In either case we obtain positive coherent information arbitrarily
close to $I/D$, and hence $P\ge Q\ge Q^{(1)}>0$.
\end{proof}

\subsection{Balanced couplings \texorpdfstring{($r=-1$)}{(r = -1)}}
\label{sec:balance}

For $r=-1$, the coefficients $\chi(z)$ and $\chi(-z)$ in
Eq.~\eqref{eq:scalar-probes} are complex conjugates, so
$\Delta_2=0$ for every perturbation. The two symplectic products
in the cubic argument now coincide, since $-r\kappa=\kappa$.
We may therefore need higher moments. If the first nonzero term
has even order, replacing $H$ by $-H$ leaves its sign unchanged.
A symmetry of the balanced coupling lets us reverse the sign
regardless of the order.

Indeed, Eq.~\eqref{eq:normal} gives
\begin{equation}
 U_{-1}|x,j\rangle=|x+j,x-j\rangle.
 \label{eq:sum-difference}
\end{equation}
Inverting $x$ exchanges and inverts the outputs. Thus
$U_{-1}(\Pi\otimes I)=(\Pi\otimes\Pi)F_{BE}U_{-1}$, where
$F_{BE}$ swaps the outputs. Taking partial traces gives
\begin{equation}
 \cN_B(\Pi\rho\Pi)=\Pi\cN_E(\rho)\Pi,\qquad
 \cN_E(\Pi\rho\Pi)=\Pi\cN_B(\rho)\Pi.
 \label{eq:signal-swap}
\end{equation}
These identities hold for any environment. For a pure environment
the channels are complementary, so
\begin{equation}
 I_c(\Pi\rho\Pi,\cN_B)=-I_c(\rho,\cN_B).
 \label{eq:ic-sign}
\end{equation}
Any difference in output entropies thus certifies positive capacity.

When can the entropies agree for every input?
Equation~\eqref{eq:scalar-probes} becomes
\begin{equation}
 \cN_B(w(p,q))=\chi(p,q)w(p,2q),\qquad
 \cN_E(w(p,q))=\overline{\chi(p,q)}w(p,2q).
 \label{eq:balanced-weyls}
\end{equation}
An inversion center relates the phases of the coefficients by a
single displacement, making the outputs unitarily equivalent.
To prove necessity, suppose the entropies agree throughout a
neighborhood of $I/D$. For every traceless Hermitian $H$, the two
power series in Eq.~\eqref{eq:scalar-entropy} then agree term by
term. In fact, agreement through a finite order suffices.

\begin{lemma}\label{lem:single}
Let $\psi$ be a pure $n$-qudit environment and let
$\cN_B,\cN_E$ be as in Eq.~\eqref{eq:balanced-weyls}.
If
\begin{equation}
 \Tr[\cN_B(H)^k]=\Tr[\cN_E(H)^k]
 \label{eq:balanced-moments}
\end{equation}
for every traceless Hermitian $H$ and every
$2\le k\le 1+n(d-1)$, then $\psi$ has an inversion center.
If $\chi_\psi$ is nowhere zero, equality at $k=3$ alone suffices.
\end{lemma}

A center was known to imply zero capacity for $s=t$~\cite[Theorem~5]{BJ},
$s=-t$~\cite[Theorem~3]{SunJin}, and the balanced normal
form~\cite[Lemma~4 and Theorem~3]{Private} (set $g=h=1/2$ there
and reflect the second output). We give the recovery unitary
explicitly and use Lemma~\ref{lem:single}, proved in
Appendix~\ref{app:center}, for the converse.

\Needspace{9\baselineskip}
\begin{proof}[Proof of Theorem~\ref{thm:splitter}(ii)]
\emph{Environments with an inversion center.}
For a center $c=(p_0,q_0)$ and $z=(p,q)$,
Eq.~\eqref{eq:center-character} gives
$\overline{\chi(z)}=\omega^{-2[c,z]}\chi(z)$.
To cancel this phase, take $W=w(p_0,2q_0)$.
Since $[(p_0,2q_0),(p,2q)]=2[c,z]$, Eq.~\eqref{eq:balanced-weyls} gives
\[
 W\cN_E(w(p,q))W^\dagger
 =\overline{\chi(z)}\,\omega^{2[c,z]}w(p,2q)
 =\cN_B(w(p,q)).
\]
The Weyl operators form a basis, so $\cN_B$ is selfcomplementary
and $P=Q=0$.

\Needspace{11\baselineskip}
\smallskip
\noindent\emph{Environments without an inversion center.}
By the contrapositive of Lemma~\ref{lem:single}, some traceless
Hermitian $H$ has $\Delta_k\ne0$ for some $k\le 1+n(d-1)$.
Fix this $H$ and take the least such $k$, necessarily $k\ge3$
since $\Delta_2=0$.
For $\rho_\epsilon=(I+\epsilon H)/D$, Eq.~\eqref{eq:scalar-entropy}
gives
\[
 (\ln 2) I_c(\rho_\epsilon,\cN_B)
 =\frac{(-\epsilon)^k}{k(k-1)}\Delta_k+O(\epsilon^{k+1}).
\]
The output entropies differ for all sufficiently small $\epsilon>0$.
By Eq.~\eqref{eq:ic-sign}, either $\rho_\epsilon$ or
$\Pi\rho_\epsilon\Pi$ gives positive coherent information.
Both approach $I/D$ as $\epsilon\to0$, and $P\ge Q\ge Q^{(1)}>0$.
\end{proof}

\smallskip
\noindent\emph{Proof idea of Lemma~\ref{lem:single}.}
Multiplying Eq.~\eqref{eq:center-character} over a list with
$\sum_i z_i=0$ shows that a center forces $\prod_i\chi(z_i)$ to be real.
We recover these product identities from the output moments
and use them to construct a common center. Different orders of
the Weyl operators can contribute phases that cancel, but only
for lists longer than $d$. For such lists we realize the product,
up to a phase, as a trace of displaced copies of $\psi$ along a
closed path. A nonzero overlap between nonadjacent vertices lets
us split the path and apply induction. Otherwise only the two
directions around the path contribute. For one qudit, the order
$d$ is optimal (Appendix~\ref{app:center}).

Luo and Xiong~\cite[Sec.~6, Eq.~(30)]{Hadamard} asked which pure
environments allow recovery of the receiver's output from the one
obtained by reflecting the environment. In Eq.~\eqref{eq:sum-difference},
reflecting $j\mapsto-j$ exchanges the outputs, even after the common
rescaling $V_{1/2}$ of Ref.~\cite{Hadamard}. For a pure environment
the reflected channel is therefore the complement. Recovery by a
channel implies antidegradability and hence $Q=0$.
By Theorem~\ref{thm:splitter}(ii), this requires an inversion center,
which in turn gives unitary recovery. This answers the pure-environment
question in odd prime local dimension.

\subsection{How many inversion centers can a pure state have?}
\label{sec:inversion}

For a balanced coupling, one inversion center suffices to rule out
transmission. Both stabilizer states and some pure magic states have
this symmetry. The number of centers distinguishes them.

\begin{proposition}\label{prop:centers}
Let $\mathcal C_\psi$ be the set of inversion centers of a pure state
$\psi$. If $c_0\in\mathcal C_\psi$, then
\begin{equation}
 \mathcal C_\psi=c_0+K_\psi.
 \label{eq:centers}
\end{equation}
Thus a pure state has either no centers or $d^j$ centers, where
$j=\dim K_\psi\le n$. It has $D=d^n$ centers if and only if it is a
stabilizer state.
\end{proposition}

\begin{proof}
Since $A(c_0)$ preserves $\psi$, another inversion $A(c)$ preserves
$\psi$ exactly when their product does. This product is a displacement
up to a phase,
\[
 A(c)A(c_0)=w(2c)w(-2c_0)
 =\omega^{-2[c,c_0]}w\bigl(2(c-c_0)\bigr).
\]
The phase cancels under conjugation. Hence $c$ is a center precisely
when $2(c-c_0)\in K_\psi$, or equivalently $c-c_0\in K_\psi$ since
$2$ is invertible. This proves Eq.~\eqref{eq:centers}.

Thus, whenever a center exists, the number of centers equals
$|K_\psi|$, which is $D$ exactly for stabilizer states
(Sec.~\ref{sec:weyls}). The stabilizer argument in Sec.~\ref{sec:unbal}
gives zero capacity for every fully nonzero coupling, including $U_{-1}$.
Theorem~\ref{thm:splitter}(ii) therefore guarantees a center for every
stabilizer state.
\end{proof}

For each $c$, the two eigenspaces of $A(c)$ are proper subspaces
since $A(c)$ is unitarily equivalent to $\Pi$.
Their union over the finitely many $c\in V$ has Haar measure zero
on the unit sphere. Thus almost every pure environment permits
transmission for every fully nonzero coupling.

For a single qudit, a stabilizer state has $d$ centers, whereas a
pure magic state has at most one. Can a change of phase remove this
last center?

\Needspace{10\baselineskip}
\section{How much quantum communication can a phase change restore?}
\label{sec:rates}

The equal superposition in Example~\ref{ex:one-weyl-direction}
permits transmission for every unbalanced coupling. For the balanced
coupling, inversion about $(0,1/2)$ exchanges the two occupied levels
and leaves their superposition invariant, so the capacity vanishes.
We keep this coupling and the populations fixed and vary only the
relative phase.

\begin{example}[Moving or removing the inversion center]
\label{ex:same-env}
Let $\cN_\theta$ and $\cN_\theta^c$ be the channels to $B$ and $E$
for $U_{-1}$ in Eq.~\eqref{eq:sum-difference} and the single-qudit
environment
\begin{equation}
 |\psi_\theta\rangle=\frac{|0\rangle+e^{i\theta}|1\rangle}{\sqrt2},
 \qquad \theta\in\mathbb R.
 \label{eq:phasepure}
\end{equation}
The phase is fixed throughout transmission and known to both parties.
Only shifts by $0,\pm1$ connect the occupied levels. From
Eq.~\eqref{eq:main-weyl} we obtain
\[
 \chi_{\psi_\theta}(p,q)=
 \begin{cases}
 (1+\omega^{-p})/2,&q=0,\\
 e^{\pm i\theta}\omega^{-p/2}/2,&q=\pm1,\\
 0,&\text{otherwise}.
 \end{cases}
\]
Changing $\theta$ leaves every Weyl coefficient unchanged in modulus.
By Eq.~\eqref{eq:balanced-weyls} and Weyl orthogonality, the purity of
each output is therefore independent of $\theta$ for every fixed input.

Only the origin gives modulus one, so $K_{\psi_\theta}=\{0\}$.
Each state is magic and has at most one center by
Proposition~\ref{prop:centers}. An inversion about $(p,q)$ acts on
basis labels by $j\mapsto2q-j$. To preserve $\{0,1\}$ it must exchange
the two labels, forcing $q=1/2$. Now
\[
 A(p,1/2)|\psi_\theta\rangle
 =\frac{e^{i\theta}\omega^{-p}|0\rangle+\omega^p|1\rangle}{\sqrt2}.
\]
This equals $\pm|\psi_\theta\rangle$ precisely when
$e^{i\theta}=\pm\omega^p$. Since $d$ is odd, these are exactly the
$2d$th roots of unity. Theorem~\ref{thm:splitter} gives
\begin{equation}
 Q^{(1)}(\cN_\theta)=0
 \quad\Longleftrightarrow\quad Q(\cN_\theta)=0
 \quad\Longleftrightarrow\quad \theta\in\frac{\pi}{d}\mathbb Z .
 \label{eq:phase-zeros}
\end{equation}
The zeros at $0$ and $\pi$ follow from the real-coherence case of
Ref.~\cite[Theorem~10]{XiongCoupling}. Shifts by $2\pi/d$ act by local
unitaries on the outputs [Eq.~\eqref{eq:phase-sym}], so these two cases
account for all the listed zeros. Theorem~\ref{thm:splitter} gives
positive single-use coherent information at every other phase.

For instance, changing the phase from $0$ to $2\pi/d$ moves the center
from $(0,1/2)$ to $(1,1/2)$ and leaves the capacity zero. Changing it
to $\pi/2$ removes the center and restores transmission for every odd
prime $d$.
\end{example}

For this family, the first possible nonzero term in the expansion
of coherent information about $I/d$ occurs at order $d$
(Appendix~\ref{app:center}).
What rate can phase control restore, and how closely does the
maximum single-use coherent information approximate it?

\begin{theorem}[Quantum capacity under phase control]
\label{thm:rate}
For the channel $\cN_\theta$ of Example~\ref{ex:same-env},
\begin{equation}
 Q^{(1)}(\cN_\theta)
 \ \asymp\ Q(\cN_\theta)
 \ \asymp\ \frac{|\sin(d\theta)|}{d^3}
 \label{eq:rate}
\end{equation}
for every odd prime $d$ and every real $\theta$. Here $f\asymp g$ means
that $cg\le f\le Cg$ for positive constants $c,C$ independent of $d$
and $\theta$.
\end{theorem}

The best rate attainable by varying the phase alone is of order
$d^{-3}$ qubits per use. The fixed phase $\pi/2$ attains this order
for every odd prime $d$. Even arbitrarily close to a zero, joint
coding can improve on $Q^{(1)}$ by at most a universal factor.
By comparison, unequal populations can sustain a rate bounded
away from zero independently of $d$~\cite{BJ,SunJin}.

The earlier magic bounds do not detect this decay. Since
$K_{\psi_\theta}=\{0\}$, the mean state is $I/d$~\cite{Gauss}.
The modified relative entropy of magic~\cite{BJ} thus bounds $Q$
by $\log_2 d$ at every phase~\cite{SunJin,Transport}.
The weighted magic bound on $Q^{(1)}$ also gives $\log_2 d$ whenever
$Q^{(1)}>0$~\cite[Definition~4.1 and Proposition~4.3]{SunJinJin}.
Comparison with a mixture of the channels at neighboring zeros gives
$Q=O(d^{-2}\log d)$ by continuity (Appendix~\ref{app:mixed}).
This already implies decay with $d$, but leaves its order and phase
dependence open.

\Needspace{9\baselineskip}
\begin{proof}[Proof of Theorem~\ref{thm:rate}]
We use a family of classical distributions to estimate the entropy
difference $S(B)-S(E)$, first for a specific input and then in the
presence of arbitrary correlations with other channel uses.

\smallskip
\noindent\emph{An achievable rate.}
A pure input gives $S(B)=S(E)$. For a computational basis mixture with
populations $p_x$, the outputs have distributions $(p_y+p_{y-1})/2$
and $(p_y+p_{y+1})/2$, which differ only by a cyclic shift.
We therefore need a mixed input with coherence in this basis.

The occupied levels of the environment differ by one. By
Eq.~\eqref{eq:balanced-weyls}, the channels annihilate all powers of
$X$ except $I,X,X^{-1}$, and map $X$ to $e^{i\theta}X^2/2$ at $B$ and
$e^{-i\theta}X^2/2$ at $E$. Mixing eigenstates of $X$ thus keeps both
outputs diagonal in the Fourier basis. Their eigenvalues sample
\[
 p_j^{(u)}(\beta)=\frac{1+u\cos(\beta+2\pi j/d)}d,\qquad
 0\le j<d,\quad 0\le u\le1,
\]
at $\beta=\theta-\gamma$ and $-\theta-\gamma$, respectively.
Here $\Tr(\rho X^{-1})=u e^{-i\gamma}$, with $\gamma$ arbitrary
when $u=0$.

To compare entropies, Appendix~\ref{app:lower} uses the product
$\prod_j(z+p_j^{(u)}(\beta))$ for $z>0$. It depends on $\beta$ only
through $\cos(d\beta)$. The two cosine values differ by
$2\sin(d\theta)\sin(d\gamma)$. An unequal mixture
of two adjacent Fourier states [Eq.~\eqref{eq:ranktwo}] maximizes this
difference while keeping $u$ close enough to one to give
$Q^{(1)}(\cN_\theta)\ge c|\sin(d\theta)|/d^3$.

\smallskip
\noindent\emph{An upper bound for joint inputs.}
To control the gain from coding across $m$ uses, replace one receiver
output at a time by its complementary output. With
$F_i=E_1\cdots E_{i-1}B_{i+1}\cdots B_m$, this gives
\[
 S(B^m)-S(E^m)=\sum_{i=1}^m\bigl[S(B_iF_i)-S(E_iF_i)\bigr].
\]
We therefore need a single-use estimate that allows the input to be
correlated with a reference. Appendix~\ref{app:entropy} proves that for
every finite $F$ and every $\rho_{AF}$,
\begin{equation}
 |S(BF)-S(EF)|\le C\,\frac{|\sin(d\theta)|}{d^3},
 \label{eq:side-entropy}
\end{equation}
with $C$ independent of $F$, the state, $d$, and $\theta$.
Although the joint spectra need no longer have the cosine form,
the phase symmetries and a trace formula of
Hein\"avaara~\cite{Heinavaara} express the entropy difference itself
as a probability average of classical entropy differences for the same
distributions with $u=1$ [Eq.~\eqref{eq:average}]. A bound uniform in
$\gamma$ then suffices.

For term $i$, apply the other $m-1$ isometries first and retain
$A_iF_i$. The resulting state may depend on $\theta$, but
Eq.~\eqref{eq:side-entropy} holds uniformly over all such states.
Summing the bounds in the telescoping identity~\cite{LeungSmith},
dividing by $m$, and using Eq.~\eqref{eq:regularized-ic-reader} gives $Q(\cN_\theta)\le C|\sin(d\theta)|/d^3$, completing the proof.
\end{proof}

\smallskip
\noindent\emph{What changes for a mixed environment?}
For odd $d$, the phase $\pi/2$ lies midway between the zeros
$\pi/2\pm\pi/(2d)$. At this midpoint the rate is of order $d^{-3}$.
Now choose either neighboring zero with equal probability at each use,
independently across uses.
Neither party learns the choice. The mixed environment is still magic,
has equal populations, and has no inversion center. Yet the capacity
is zero. A register purifying the environment can store the phase label.
Measuring this register tells us which unitary to apply to $E$ to
reproduce the receiver's output (Appendix~\ref{app:mixed}).

The input construction in Theorem~\ref{thm:splitter} also relies on
purity. For every fully nonzero coupling and every environment $\sigma$,
\begin{equation}
 I_c(I/D,\cN_B)=-S(\sigma)
 \label{eq:mixed-uniform}
\end{equation}
by Appendix~\ref{app:mixed}. For a mixed environment, continuity makes
the coherent information strictly negative throughout some neighborhood
of $I/D$.

\smallskip
\noindent\emph{Open questions.}
For pure environments, single-use coherent information decides positivity.
For the phase family it also gives the optimal order of the rate.
Can the inequality $Q(\cN_\theta)\ge Q^{(1)}(\cN_\theta)$ ever be strict?
The mixed example above shows that absence of an inversion center
no longer guarantees transmission, but it has $Q^{(1)}=Q=0$.
Can a fully nonzero coupling with a mixed environment give
$Q^{(1)}=0$ and $Q>0$?

\Needspace{16\baselineskip}
\section*{Acknowledgments}

This work was supported by the National Natural Science
Foundation of China (Grant Nos.~12671165 and 12201555), the
Natural Science Foundation of Hunan Province (Grant
No.~2025JJ50050), and the Hunan Basic Science Research Center for
Mathematical Analysis (Grant No.~2024JC2002).\par

\section*{Author contributions}

The authors formulated the research questions and directed the mathematical
analysis. They used OpenAI ChatGPT (Codex, GPT-6) for literature searches,
mathematical derivations, proof checks, numerical cross-checks, drafting,
and editing. This included assistance with deriving and checking
the rate bounds in Theorem~\ref{thm:rate}.
The authors take responsibility for the results and their presentation.

\section*{Data availability}

The results are analytical. All derivations and examples are included
in the article and its appendices.

\Needspace{16\baselineskip}
\appendix
\numberwithin{equation}{section}
\renewcommand{\theHequation}{app.\Alph{section}.\arabic{equation}}

\section{Recovering an inversion center from output moments}
\label{app:center}

\noindent\emph{Proof of Lemma~\ref{lem:single}.}
Write $\chi=\chi_\psi$ and $K=1+n(d-1)$. By
Eq.~\eqref{eq:center-character}, we seek a single $c\in V$ such that
$\overline{\chi(z)}=\omega^{[-2c,z]}\chi(z)$ for all $z\in V$.
Multiplying these equations along any list $z_1,\ldots,z_k$ with
$\sum_i z_i=0$ eliminates $c$ and gives
\[
 \overline{\prod_i\chi(z_i)}
 =\omega^{[-2c,\sum_i z_i]}\prod_i\chi(z_i)
 =\prod_i\chi(z_i).
\]
We first derive two identities from the output moments. We then use
them to prove by induction that these products are real for all
zero-sum lists of length at most $K$. Finally, we recover a common
center from these relations.

\subsection{Two identities from the output moments}
\label{app:coeff}

\noindent\emph{From powers to products.}
Fix $2\le k\le K$. To extract a product of $k$ characteristic
function values from Eq.~\eqref{eq:balanced-moments}, we need to
choose the $k$ Weyl labels independently. First extend the moment
equality to arbitrary Hermitian $H$ by writing $H=H_0+\lambda I$
with $\Tr H_0=0$. In the binomial expansion, the terms of degree
zero and one in $H_0$ agree by unitality and trace preservation,
and the others agree by hypothesis. If only the third moment is
assumed equal, this argument still works at $k=3$ because the
second moments agree automatically by Eq.~\eqref{eq:balanced-weyls}
and Weyl orthogonality.

Now put $H=\sum_i t_i H_i$ with $H_i$ Hermitian and $t_i$
independent real variables. At either output write $X_i=\cN_j(H_i)$,
$j=B,E$. The coefficient of $t_1\cdots t_k$ in
$\Tr[(\sum_i t_i X_i)^k]$ is the sum of the $k!$ traces in which
each index occurs once. Cyclic rotation leaves each trace unchanged,
so we represent each cyclic order by starting at index $1$. Put
\[
 \mathcal O_k=\{\pi\in S_k:\pi(1)=1\},\qquad
 T_k(X_1,\ldots,X_k)=
 \sum_{\pi\in\mathcal O_k}\Tr(X_{\pi(1)}\cdots X_{\pi(k)}).
\]
Each of the $(k-1)!$ orders accounts for $k$ rotations, so the
coefficient is $kT_k$. For example, at $k=3$ it is
$3\Tr(X_1X_2X_3)+3\Tr(X_1X_3X_2)$. This count holds even when
some matrices coincide, since the variables still distinguish
their indices. Comparing coefficients and cancelling $k$ over
$\mathbb C$ gives
\begin{equation}
 T_k(\cN_B(H_1),\ldots,\cN_B(H_k))
 =T_k(\cN_E(H_1),\ldots,\cN_E(H_k)).
 \label{eq:balanced-polar}
\end{equation}
Both sides are complex multilinear, so the identity extends from
Hermitian matrices to arbitrary $H_i$.

\Needspace{13\baselineskip}
\smallskip
\noindent\emph{The first identity.}
Choose $H_i=w(z_i)$ and put $C=\prod_i\chi(z_i)$.
By Eq.~\eqref{eq:balanced-weyls}, both outputs have label $Lz_i$,
where $L(p,q)=(p,2q)$, with coefficients $\chi(z_i)$ and
$\overline{\chi(z_i)}$, respectively. Since $L$ is invertible, only
lists with $\sum_i z_i=0$ contribute to the trace.
For such a list and $\pi\in\mathcal O_k$, write
\[
 e_\pi=\frac12\sum_{i<j}[z_{\pi(i)},z_{\pi(j)}]\in\mathbb F_d.
\]
The Weyl product law and $[Lx,Ly]=2[x,y]$ give
\[
 \prod_{i=1}^k w(z_{\pi(i)})=\omega^{e_\pi}I,\qquad
 \prod_{i=1}^k w(Lz_{\pi(i)})=\omega^{2e_\pi}I.
\]
Thus the two traces for order $\pi$ in Eq.~\eqref{eq:balanced-polar}
are $DC\omega^{2e_\pi}$ and $D\overline C\omega^{2e_\pi}$. Hence
\[
 (C-\overline C)\sum_{\pi\in\mathcal O_k}\omega^{2e_\pi}=0.
\]

This would force $C$ to be real unless the phases cancel.
To handle cancellation, we will work with the Weyl expansion of
the environment itself. Its labels $z_i$ give phases $\omega^{e_\pi}$,
so we first remove the factor $2$ in the exponents. Let $m_a$ count
the orders with $e_\pi=a$, representing $a$ in $\{0,\ldots,d-1\}$,
and set $f(X)=\sum_{a=0}^{d-1}m_aX^a\in\mathbb Z[X]$.
If $C\ne\overline C$, then $f(\omega^2)=0$. Since $d$ is an odd prime,
$\omega^2$ and $\omega$ have the same minimal polynomial
$\Phi_d(X)=1+X+\cdots+X^{d-1}$ over $\mathbb Q$. Thus
\[
 0=f(\omega^2)\quad\Longrightarrow\quad\Phi_d\mid f
 \quad\Longrightarrow\quad f(\omega)=\sum_{\pi\in\mathcal O_k}\omega^{e_\pi}=0.
\]
The case $C=\overline C$ is automatic. In both cases we obtain
\begin{equation*}
 (C-\overline C)\sum_{\pi\in\mathcal O_k}\omega^{e_\pi}=0
 \qquad\text{whenever }\ \sum_i z_i=0.
 \tag{I}\label{eq:unscaled-sum}
\end{equation*}

For $k\le d$, the phase sum in \eqref{eq:unscaled-sum} cannot
vanish. Indeed, if $f(\omega)=0$, then $\Phi_d\mid f$ and
$\deg f\le d-1$, so $f=m\Phi_d$ for a positive integer $m$.
Evaluating at $1$ gives
\[
 (k-1)!=|\mathcal O_k|=f(1)=md,
\]
which is impossible since $d$ is prime. For one qudit, $K=d$,
so \eqref{eq:unscaled-sum} already gives all the required product
relations. For several qudits, longer lists may occur.

\smallskip
\noindent\emph{The second identity.}
When the phase sum vanishes, \eqref{eq:unscaled-sum} gives no
information about the individual product $C$. To isolate $C$,
we use purity. Each $\chi(z)=\langle\psi|w(-z)|\psi\rangle$ is an
overlap, suggesting that we realize $C$ through a cyclic product
of overlaps between displaced copies of $|\psi\rangle$.
We first derive an identity for their projectors
$P_v=w(v)\psi w(v)^\dagger$.

Replacing $P_v$ by $\Pi P_{-v}\Pi$ conjugates the characteristic
function of $\psi$ while preserving the displacement phases. Indeed,
Eq.~\eqref{eq:char-reader} and $\Pi w(z)\Pi=w(-z)$ give
\[
 P_v=\frac1D\sum_z\omega^{[v,z]}\chi(z)w(z),\qquad
 \Pi P_{-v}\Pi=\frac1D\sum_z\omega^{[v,z]}\overline{\chi(z)}w(z),
\]
where we replaced $z$ by $-z$ in the second sum. Expand $T_k$
first with $P_{v_i}$ in slot $i$, then with $\Pi P_{-v_i}\Pi$,
and subtract. For fixed labels $z_i$, the displacement factor
$\omega^{\sum_i[v_i,z_i]}$ is independent of the order of the
factors. Only zero-sum lists contribute, and each contributes
\[
 D^{1-k}\omega^{\sum_i[v_i,z_i]}
 (C-\overline C)\sum_{\pi\in\mathcal O_k}\omega^{e_\pi},
\]
which vanishes by \eqref{eq:unscaled-sum}. Simultaneous conjugation
by $\Pi$ leaves every trace unchanged, so we obtain
\begin{equation*}
 T_k(P_{v_1},\ldots,P_{v_k})=T_k(P_{-v_1},\ldots,P_{-v_k})
 \qquad(v_1,\ldots,v_k\in V).
 \tag{II}\label{eq:one-displaced}
\end{equation*}
The freedom to choose the $v_i$ will let us realize the prescribed
product $C$ in one trace and control the other orders.

\Needspace{12\baselineskip}
\subsection{An induction on the length of a zero-sum list}
\label{app:cycle}

We now prove that for every $1\le k\le K$ and every list in $V$,
with repetitions allowed,
\begin{equation}
 \sum_{i=1}^k z_i=0
 \quad\Longrightarrow\quad C=\prod_{i=1}^k\chi(z_i)\in\mathbb R.
 \label{eq:real-relation}
\end{equation}
For $k=1,2$ the products are $1$ and $|\chi(z_1)|^2$. For
$3\le k\le d$, the claim follows from \eqref{eq:unscaled-sum}
and the nonvanishing of the phase sum. In particular, the third
moment alone gives
\[
 \chi(x)\chi(y)\overline{\chi(x+y)}\in\mathbb R
 \qquad(x,y\in V).
\]
The use of triple products to recover phase information is familiar
from Fourier analysis~\cite{Kakarala}.

Fix $d<k\le K$ and assume Eq.~\eqref{eq:real-relation} for shorter
lists. A zero coefficient gives $C=0$, and a zero label can be
deleted since $\chi(0)=1$. We may therefore assume that all $z_i$
and all $\chi(z_i)$ are nonzero. By \eqref{eq:unscaled-sum}, only
the case $\sum_{\pi\in\mathcal O_k}\omega^{e_\pi}=0$ remains.

\smallskip
\noindent\emph{Realizing the product along a closed path.}
Write $|\varphi_v\rangle=w(v)|\psi\rangle$, so
$P_v=|\varphi_v\rangle\langle\varphi_v|$. The Weyl product law gives
\begin{equation}
 \langle\varphi_v|\varphi_u\rangle
 =\langle\psi|w(-v)w(u)|\psi\rangle
 =\omega^{-[v,u]/2}\chi(v-u).
 \label{eq:displaced-overlap}
\end{equation}
Since the projectors have rank one, the trace of their product is
a cyclic product of overlaps~\cite{CW}. With $v_{k+1}=v_1$,
\[
 \Tr(P_{v_1}\cdots P_{v_k})
 =\prod_{i=1}^k\langle\varphi_{v_i}|\varphi_{v_{i+1}}\rangle
 =\omega^{-\frac12\sum_i[v_i,v_{i+1}]}
       \prod_{i=1}^k\chi(v_i-v_{i+1}).
\]
To obtain $C$, we want $v_i-v_{i+1}=z_i$. Set
\[
 v_1=0,\qquad v_{i+1}=v_i-z_i\quad(1\le i\le k).
\]
The path closes because $v_{k+1}=-\sum_i z_i=0$.
Since $v_i=-\sum_{j<i}z_j$, we have
\[
 [v_i,v_{i+1}]=-[v_i,z_i]=\sum_{j<i}[z_j,z_i].
\]
Consequently,
\[
 \Tr(P_{v_1}\cdots P_{v_k})=\omega^{-e}C,\qquad
 e=\frac12\sum_{i<j}[z_i,z_j].
\]

\Needspace{9\baselineskip}
\smallskip
\noindent\emph{Choosing the order of the steps.}
Consider the two directions around this path. Reversing the
direction conjugates the trace, since taking the adjoint reverses
the order of the projectors and a cyclic rotation restores the
first index. Negating the vertices preserves $e$ and conjugates
each $\chi(z_i)$. Thus the four traces are
\[
 \begin{array}{c@{\qquad}cc}
 \toprule
 \text{Vertices}
 &\text{Forward }(1,2,\ldots,k)
 &\text{Reverse }(1,k,\ldots,2)\\
 \midrule
 v_1,\ldots,v_k &\omega^{-e}C&\omega^e\overline C\\
 -v_1,\ldots,-v_k &\omega^{-e}\overline C&\omega^e C\\
 \bottomrule
 \end{array}
\]
The difference of the row sums is
\[
 (\omega^{-e}C+\omega^e\overline C)-(\omega^{-e}\overline C+\omega^e C)
 =(\omega^{-e}-\omega^e)(C-\overline C).
\]
For $e=0$ the difference vanishes for every $C$. For $e\ne0$ it
vanishes only if $C$ is real, since $d$ is odd.

We can always arrange $e\ne0$ in the case under consideration.
Reordering the $z_i$ preserves their sum and $C$ but replaces $e$
by $e_\pi$. Since $\sum_{\pi\in\mathcal O_k}\omega^{e_\pi}=0$,
some $e_\pi$ is nonzero, as otherwise every summand would be $1$.
Relabel the $z_i$ in such an order and construct the path again.

We have now fixed the order of the \emph{steps} $z_i$ to obtain a
nonzero phase exponent. The permutations in \eqref{eq:one-displaced}
order the \emph{projectors} at the resulting fixed vertices.
The table accounts for only two of the $(k-1)!$ cyclic orders.
To deal with the others, we ask whether the path can be split into
two shorter paths.

\Needspace{15\baselineskip}
\smallskip
\noindent\emph{Splitting the path.}
For two nonadjacent vertices $v_i,v_j$, with $2\le j-i\le k-2$,
the chord has label $h=v_i-v_j=z_i+\cdots+z_{j-1}$. Traversing it
in opposite directions closes the two parts of the path and gives
the zero-sum lists
\[
 (z_i,\ldots,z_{j-1},-h)
 \qquad\text{and}\qquad
 (z_j,\ldots,z_k,z_1,\ldots,z_{i-1},h).
\]
Their lengths $j-i+1$ and $k-(j-i)+1$ are both less than $k$.
By induction their products $C_1,C_2$ are real. Since
\[
 C_1C_2=\chi(-h)\chi(h)C=|\chi(h)|^2C,
\]
any chord with $\chi(h)\ne0$ gives $C\in\mathbb R$. This covers
all repeated vertices, since adjacent vertices are distinct and
a repetition gives $h=0$ with $\chi(0)=1$.

\Needspace{14\baselineskip}
\smallskip
\noindent\emph{When every chord has zero overlap.}
Suppose $\chi(v_i-v_j)=0$ for every nonadjacent pair. These zeros
prevent division above but now eliminate all unwanted orders in
\eqref{eq:one-displaced}. Indeed, the vertices are distinct and,
by Eq.~\eqref{eq:displaced-overlap}, the only nonzero overlaps
between distinct vertices are those of neighbors along the path,
since every $\chi(z_i)$ is nonzero.

For a trace in $T_k$ to be nonzero, every consecutive pair in its
cyclic order must be neighbors, including the last and first.
Starting at vertex $1$, we can go to $2$ or $k$. Each subsequent
step is forced, since one neighbor was just visited and each
vertex must occur exactly once. Hence only $(1,2,\ldots,k)$ and
$(1,k,\ldots,2)$ survive. Negating the vertices preserves zero
overlaps, so the same two orders survive on both sides of
\eqref{eq:one-displaced}. The table now accounts for the entire
difference, giving
\[
 (\omega^{-e}-\omega^e)(C-\overline C)=0.
\]
Since $2e\ne0$ in $\mathbb F_d$, we obtain $C=\overline C$.
This completes the induction.

\subsection{Extending the phase function to a character}
\label{app:relations}

Let
\[
 \mathcal S=\{z\in V:\chi(z)\ne0\},\qquad
 \gamma(z)=\frac{\overline{\chi(z)}}{\chi(z)}
 \quad(z\in\mathcal S).
\]
By Eq.~\eqref{eq:center-character}, our goal is to find $c\in V$
such that
\begin{equation}
 \gamma(z)=\omega^{[-2c,z]}\qquad(z\in\mathcal S).
 \label{eq:gamma}
\end{equation}
Equivalently, we must extend $\gamma$ to a character of the additive
group $V$. Indeed, every character takes values in the $d$th roots
of unity since $dz=0$. Its exponent is additive and hence linear
over the prime field $\mathbb F_d$. By nondegeneracy of the
symplectic form and invertibility of $2$, every such functional
has the form $z\mapsto[-2c,z]$.

For a zero-sum list in $\mathcal S$ of length at most $K$, the
product $C$ is real and nonzero by Eq.~\eqref{eq:real-relation}.
Hence
\[
 \prod_i\gamma(z_i)=\frac{\overline C}{C}=1.
\]
Also, $\mathcal S=-\mathcal S$ and $\gamma(-z)=\gamma(z)^{-1}$.

\smallskip
\noindent\emph{When $\chi$ is nowhere zero.}
If $\mathcal S=V$, the product identity for $x,y,-x-y$ gives
\[
 1=\gamma(x)\gamma(y)\gamma(-x-y)
 =\frac{\gamma(x)\gamma(y)}{\gamma(x+y)}
 \qquad(x,y\in V).
\]
Thus $\gamma$ is already a character. Since the reality of the
triple products follows from the third moment alone, this proves
the last assertion of Lemma~\ref{lem:single}.

\smallskip
\noindent\emph{When $\chi$ has zeros.}
For $x,y\in\mathcal S$, the sum $x+y$ may lie outside $\mathcal S$.
To avoid taking phases at intermediate sums, first match $\gamma$
on a basis and then check the remaining points using longer lists.

Choose a basis $b_1,\ldots,b_\ell$ of $\operatorname{span}\mathcal S$
from $\mathcal S$. Since $d\le K$, applying the product identity to
$d$ copies of $b_i$ gives $\gamma(b_i)^d=1$. Write
$\gamma(b_i)=\omega^{a_i}$ with $a_i\in\mathbb F_d$. Define a
linear functional by $b_i\mapsto a_i$ on this span and extend it
to $V$ by completing the basis. As above, the extension has the
form $z\mapsto[-2c,z]$ for some $c\in V$. Thus a single $c$ satisfies
\[
 [-2c,b_i]=a_i\qquad(1\le i\le\ell).
\]

\Needspace{14\baselineskip}
For any $z\in\mathcal S$, write $z=\sum_i u_i b_i$, choosing
integer representatives with $|u_i|\le(d-1)/2$. Start a list with
$z$ and append $u_i$ copies of $-b_i$ when $u_i>0$, or $-u_i$
copies of $b_i$ when $u_i<0$. Its sum is zero and every entry
lies in $\mathcal S$. Since $\ell\le2n$, its length satisfies
\[
 1+\sum_i|u_i|\le1+\frac{\ell(d-1)}2\le1+n(d-1)=K.
\]
This is the source of the moment bound in Lemma~\ref{lem:single}.
The product identity gives $1=\gamma(z)\prod_i\gamma(b_i)^{-u_i}$,
so
\[
 \gamma(z)=\prod_i\gamma(b_i)^{u_i}
 =\omega^{\sum_i u_i a_i}
 =\omega^{[-2c,\sum_i u_i b_i]}=\omega^{[-2c,z]}.
\]
Thus Eq.~\eqref{eq:gamma} holds on $\mathcal S$, and outside
$\mathcal S$ both sides of Eq.~\eqref{eq:center-character} vanish.
Hence $c$ is an inversion center of $\psi$.\hfill$\square$

\Needspace{8\baselineskip}
\smallskip
\noindent\emph{Sharpness for one qudit.}
In Example~\ref{ex:same-env}, $d$ copies of $(0,1)$ give the
product $\chi_{\psi_\theta}(0,1)^d=2^{-d}e^{id\theta}$, real
precisely at the phases in Eq.~\eqref{eq:phase-zeros}.
We show that no lower moment distinguishes the outputs.
Fix a traceless Hermitian $H$ and put $\xi=e^{i\theta}$. By
Eq.~\eqref{eq:phasepure} and linearity in the environment,
each entry of either output on $H$ is a linear combination of
$1,\xi,\xi^{-1}$. Thus
\[
 F_k(\xi)=\xi^k\bigl\{
 \Tr[\cN_\theta(H)^k]-\Tr[\cN_\theta^c(H)^k]\bigr\}
\]
is a polynomial of degree at most $2k$. At each of the $2d$
distinct roots of $\xi^{2d}=1$ the environment has a center,
so the outputs are unitarily equivalent and $F_k$ vanishes.
For $k<d$ this forces $F_k$ to vanish identically. Whenever
$\xi^{2d}\ne1$, the environment has no center. Lemma~\ref{lem:single}
with $K=d$ therefore forces a difference at order $d$ for some
traceless Hermitian $H$.

\Needspace{11\baselineskip}
\section{When the quadratic term vanishes}\label{app:scalar}

Even for an unbalanced coupling, the two outputs may have the same
purity for every input. Take $r\ne0,\pm1$, so $d\ge5$, and consider
the single-qudit state $|\psi\rangle=d^{-1/2}\sum_j\omega^{j^3}|j\rangle$.
Using $w(-p,-q)|x+q/2\rangle=\omega^{-px}|x-q/2\rangle$ gives
\[
 d\,\chi_\psi(p,q)
 =\sum_x\omega^{(x+q/2)^3-(x-q/2)^3-px}
 =\omega^{q^3/4}\sum_x\omega^{3qx^2-px}.
\]
Thus $\chi_\psi(p,0)=\delta_{p,0}$. For $q\ne0$, pairing the indices
$x+h$ and $x$ yields
\[
 |d\,\chi_\psi(p,q)|^2
 =\sum_h\omega^{3qh^2-ph}\sum_x\omega^{6qhx}=d,
\]
since $6q\ne0$ and only $h=0$ contributes.
Hence $K_\psi=\{0\}$ and $\psi$ is magic, yet
$|\chi_\psi(rz)|=|\chi_\psi(z)|$ for every $z$.
Equation~\eqref{eq:dbs-special-outputs} gives $\Delta_2=0$ for every
traceless Hermitian $H$. Writing $\rho=(I+H)/d$ proves the purity
claim by unitality. For the cubic term, take $z_1=(0,1)$, $z_2=(1,1)$,
and $z_3=(-1,-2)$. They sum to zero, all three coefficients are nonzero,
and $[z_1,z_2]=-1$. The construction in Sec.~\ref{sec:unbal} therefore
gives a positive cubic term as in Eq.~\eqref{eq:scalar-third}.

\Needspace{12\baselineskip}
\section{Why the pure environment assumption matters}\label{app:mixed}

\noindent\emph{Randomizing the phase.}
Write $\psi_\theta=|\psi_\theta\rangle\langle\psi_\theta|$ for the
environment in Eq.~\eqref{eq:phasepure}. For odd $d$, the phases
$\theta_\pm=\pi/2\pm\delta$ with $\delta=\pi/(2d)$ are consecutive
zeros in Eq.~\eqref{eq:phase-zeros}. In the basis
$\{|0\rangle,|1\rangle\}$, the mixture is
\[
 \sigma=\tfrac12(\psi_{\theta_-}+\psi_{\theta_+})
 =\tfrac12\begin{pmatrix}1&-i\cos\delta\\ i\cos\delta&1\end{pmatrix}.
\]
Every vector in a pure-state decomposition of $\sigma$ lies in its
support. A Weyl operator with nonzero shift cycles through all $d$
levels, so its eigenvectors have full support. Thus the only stabilizer
vectors in this support are the two basis vectors, whose mixtures are
diagonal. Hence $\sigma$ is magic. Its largest eigenvalue
$(1+\cos\delta)/2$ is simple, with eigenvector $|\psi_{\pi/2}\rangle$.
Any inversion preserving $\sigma$ would preserve this eigenspace,
contrary to Example~\ref{ex:same-env}.

Each component has a center, so the mixture gives zero capacity by
Ref.~\cite[Theorem~3]{Private}. To see how the complement simulates the
receiver, purify the environment as
\[
 |\Phi\rangle=\frac{|\psi_{\theta_-}\rangle|0\rangle_{R_0}
                  +|\psi_{\theta_+}\rangle|1\rangle_{R_0}}{\sqrt2}.
\]
Measuring $R_0$ in the complementary output $ER_0$ selects each
component with probability $1/2$. For each outcome the corresponding
unitary in the proof of Theorem~\ref{thm:splitter}(ii) maps the
conditional state of $E$ to that of $B$. Forgetting the outcome yields
$\cN_B(\rho)$ for every input $\rho$, proving antidegradability.

\smallskip
\noindent\emph{A bound from continuity.}
For any $\theta$, let $\Theta$ take the two neighboring zero-capacity
phases with probabilities chosen so that $\mathbb E\Theta=\theta$.
The same recovery works for $\tau=\mathbb E\psi_\Theta$, so the resulting
channel $\mathcal M$ has zero capacity. By trace norm contraction with a
reference,
\[
 \epsilon=\|\cN_\theta-\mathcal M\|_\diamond
 \le\|\psi_\theta-\tau\|_1
 =|e^{i\theta}-\mathbb E e^{i\Theta}|
 \le\tfrac12\operatorname{Var}(\Theta)\le\frac{\pi^2}{8d^2}.
\]
Indeed, $|e^{ix}-1-ix|\le x^2/2$ for $x=\Theta-\theta$, the linear term
averages to zero, and the two phases are $\pi/d$ apart.
Since $\epsilon<1$, Ref.~\cite[Corollary~14]{LeungSmith} gives
$Q(\cN_\theta)\le8\epsilon\log_2d+4h_2(\epsilon)=O(d^{-2}\log d)$
uniformly in $\theta$, where $h_2$ is the binary entropy.

\smallskip
\noindent\emph{Coherent information at the maximally mixed input.}
The input rescaling fixes $I/D$, so we may use Eq.~\eqref{eq:normal}.
For $j,k\in\mathbb F_d^n$,
\[
 U_r[(I/D)\otimes|j\rangle\langle k|]U_r^\dagger
 =\frac1D\sum_x|x+j,x+rj\rangle\langle x+k,x+rk|.
\]
Tracing out $B$ requires $j=k$, and tracing out $E$ requires $rj=rk$.
Since $r\ne0$, either trace gives $\delta_{jk}I/D$. For a purification
$\sum_j |j\rangle|v_j\rangle_{R_0}$ of $\sigma$, it follows that
$\cN_B(I/D)=I/D$ and $\cN_B^c(I/D)=(I/D)\otimes\sigma_{R_0}$, with
$\sigma_{R_0}=\sum_j|v_j\rangle\langle v_j|$.
Since $S(\sigma_{R_0})=S(\sigma)$, subtraction gives
Eq.~\eqref{eq:mixed-uniform}.

\Needspace{14\baselineskip}
\section{An achievable rate from two Fourier states}
\label{app:lower}

We construct an input whose coherent information is at least a constant
times $|\sin(d\theta)|/d^3$. To choose the two Fourier states and their
weights, we first determine how the input shifts the output spectra.

\subsection{How the input coherence shifts the two spectra}

The only nonzero shifts connecting the occupied levels in
Eq.~\eqref{eq:phasepure} are $\pm1$. Since $X^q=w(0,q)$, applying
Eq.~\eqref{eq:balanced-weyls} with the characteristic function in
Example~\ref{ex:same-env} gives
\[
 \cN_\theta(X)=\tfrac12 e^{i\theta}X^2,\qquad
 \cN_\theta^c(X)=\tfrac12 e^{-i\theta}X^2.
\]
Both channels fix $I$, act on $X^{-1}$ by taking adjoints, and
annihilate $X^q$ for $q\ne0,\pm1$.

To keep both outputs diagonal in the same basis, consider a mixture of
eigenstates of $X$,
\[
 |f_j\rangle=\frac1{\sqrt d}\sum_{x\in\mathbb F_d}\omega^{jx}|x\rangle,
 \qquad X|f_j\rangle=\omega^{-j}|f_j\rangle,\qquad
 \rho=\sum_j t_j|f_j\rangle\langle f_j|,
\]
where the $t_j$ are probabilities. The powers of $X$ form an orthogonal
basis for all operators diagonal in this Fourier basis. In the expansion
$\rho=d^{-1}\sum_q\Tr(\rho X^{-q})X^q$, only the coefficients of
$I,X,X^{-1}$ affect the outputs. Thus the input enters through a single
complex number $c_\rho=\Tr(\rho X^{-1})=\sum_jt_j\omega^j$, and
\[
 \cN_\theta(\rho)=\frac1d\left[I+
 \frac{c_\rho e^{i\theta}X^2+\overline{c_\rho}e^{-i\theta}X^{-2}}2
 \right],\qquad
 \cN_\theta^c(\rho)=\cN_{-\theta}(\rho).
\]
Write $c_\rho=u e^{-i\gamma}$, with arbitrary $\gamma$ if $u=0$.
Since $d$ is odd, the eigenvalues $\omega^{-2j}$ of $X^2$ run through
all the $d$th roots of unity. After relabeling, the two spectra are
$p^{(u)}(\theta-\gamma)$ and $p^{(u)}(-\theta-\gamma)$, where
\begin{equation}
 p_j^{(u)}(\beta)=\frac{1+u\cos(\beta+2\pi j/d)}{d},
 \qquad 0\le j<d,\quad 0\le u\le1.
 \label{eq:phase-spectra}
\end{equation}
The environment shifts the two sets of angles in opposite directions.
Writing $H_u(\beta)$ for the Shannon entropy in bits of $p^{(u)}(\beta)$,
we obtain
\begin{equation}
 I_c(\rho,\cN_\theta)=\mathcal E_u(\theta,\gamma),\qquad
 \mathcal E_u(\theta,\gamma)
 =H_u(\theta-\gamma)-H_u(-\theta-\gamma).
 \label{eq:rate-entropy}
\end{equation}
The scalar function $\mathcal E_u$ is defined for all angles. A Fourier
mixture realizes the parameters $(u,\gamma)$ precisely when
$u e^{-i\gamma}$ lies in the regular $d$-gon with vertices $\omega^j$.

\Needspace{13\baselineskip}
\subsection{Extracting the phase dependence of the entropy}
\label{app:int}

The two output states have equal moments through order $d-1$ by
unitality and Appendix~\ref{app:center} with $H=d\rho-I$. By Newton's
identities, the polynomials $\det(zI+\cN_\theta(\rho))$ and
$\det(zI+\cN_\theta^c(\rho))$ can therefore differ only in their
constant terms. This suggests comparing the products of the shifted
eigenvalues directly.

For probability vectors $p,q$ of equal length, we use~\cite{MJ,JM}
\[
 (\ln2)[H(p)-H(q)]
 =\int_0^\infty\ln\frac{\prod_j(z+p_j)}{\prod_j(z+q_j)}\,\mathrm dz.
\]
Indeed, integrate $\ln(z+x)$ up to $R$ using the primitive
$(z+x)\ln(z+x)-(z+x)$. At $R$ the terms constant and linear in $x$
cancel because the lengths and sums agree, leaving $O(R^{-1})$.
The lower endpoint gives the entropy difference, including zero entries
by continuity of $x\ln x$ at zero.

For $0<u\le1$ set $(1+dz)/u=\cosh v$, $v\ge0$. Each shifted
probability in Eq.~\eqref{eq:phase-spectra} is then $u/d$ times a
factor of the form $\cosh v+\cos\alpha=(e^v/2)|1+e^{-v+i\alpha}|^2$.
This factorization combines the equally spaced angles via
$\prod_{j=0}^{d-1}(1+t\omega^j)=1+t^d$ for odd $d$, giving
\[
 \begin{aligned}
 \prod_{j=0}^{d-1}\bigl(z+p_j^{(u)}(\beta)\bigr)
 &=\left(\frac{ue^v}{2d}\right)^d
   \left|\prod_{j=0}^{d-1}(1+e^{-v+i\beta}\omega^j)\right|^2\\
 &=\left(\frac{ue^v}{2d}\right)^d|1+e^{-dv+id\beta}|^2\\
 &=2^{1-d}\left(\frac ud\right)^d
   \bigl[\cosh(dv)+\cos(d\beta)\bigr].
 \end{aligned}
\]
All angular dependence is now in $\cos(d\beta)$. In the ratio at
$\beta=\theta-\gamma$ and $\beta=-\theta-\gamma$ the common factors
cancel. At $z=0$ we have $v=\xi_u:=\operatorname{arcosh}(1/u)$.
Using $\mathrm dz=(u/d)\sinh v\,\mathrm dv$ and setting $t=dv$ gives
\begin{equation}
 \mathcal E_u(\theta,\gamma)
 =\frac{u}{d^2\ln2}\int_{d\xi_u}^{\infty}
  \sinh(t/d)\,
  \ln\frac{\cosh t+\cos(d(\theta-\gamma))}
          {\cosh t+\cos(d(\theta+\gamma))}
  \,\mathrm dt.
 \label{eq:rate-integral}
\end{equation}
For $u=1$ the lower endpoint is zero. Even if a factor inside the
logarithm vanishes there, $\cosh t-1\sim t^2/2$ gives an integrand of
order at most $t|\ln t|$ near zero. At infinity the logarithm is
$O(e^{-t})$, so the integral converges.

\Needspace{14\baselineskip}
\subsection{Choosing the two Fourier states and their weights}

On a fixed interval away from zero, $\sinh(t/d)$ supplies a factor
of order $d^{-1}$ in addition to $d^{-2}$ in
Eq.~\eqref{eq:rate-integral}. We choose the angle $\gamma$ to make
the logarithm nonnegative and the radius $u$ to keep such an interval
within the integration range.

The difference between the two cosines is
$2\sin(d\theta)\sin(d\gamma)$. To maximize it, put
$s=|\sin(d\theta)|$ and choose $\eta\in\{1,-1\}$ with
$\eta\sin(d\theta)=s$. Either sign works if $s=0$. For
$a=\pi/(2d)$ and $\gamma=\eta a$, the cosines become $s$ and $-s$,
so the logarithm is $\ln[(\cosh t+s)/(\cosh t-s)]$.

For fixed $0<u<1$, the lower limit $d\xi_u$ grows linearly with $d$.
To keep it bounded, we need $1-u=O(d^{-2})$, since
$\cosh\xi_u-1=1/u-1\sim\xi_u^2/2$ as $u\to1$. Every point on the boundary of the $d$-gon has
modulus at least $\cos(\pi/d)=1-O(d^{-2})$. We therefore follow
the ray $u e^{-i\eta a}$ to the edge joining $1$ and
$\omega^{-\eta}=e^{-4i\eta a}$. An equal mixture would give the
midpoint $\cos(2a)e^{-2i\eta a}$, for which $\sin(d\gamma)=0$ and
the entropy difference vanishes at every phase.

Let $p$ be the weight of $|f_{-\eta}\rangle$. To solve
$u e^{-i\eta a}=(1-p)+pe^{-4i\eta a}$, rotate the edge by $2\eta a$
so that its endpoints have the same real part. This gives
\[
 u e^{i\eta a}=\cos(2a)+i\eta(1-2p)\sin(2a).
\]
The real part gives $u=\cos(2a)/\cos a$, and the imaginary part fixes
the weights of the input
\begin{equation}
 \rho_\eta=(1-p)|f_0\rangle\langle f_0|
          +p|f_{-\eta}\rangle\langle f_{-\eta}|,\qquad
 p=\frac12\left(1-\frac{\tan a}{\tan(2a)}\right)
  =\frac1{4\cos^2 a}.
 \label{eq:ranktwo}
\end{equation}
Since $0<a\le\pi/6$, we have $0<p<1$, $1/2\le u<1$, and
\[
 \frac{\xi_u^2}{2}\le\cosh\xi_u-1
 =\frac1u-1
 =\frac{2\sin(3a/2)\sin(a/2)}{\cos(2a)}
 \le3a^2.
\]
Hence $d\xi_u\le\pi\sqrt6/2<4$. By nonnegativity we can restrict the
integral to $4\le t\le5$, where $\sinh(t/d)\ge4/d$ and
$\ln[(\cosh t+s)/(\cosh t-s)]\ge 2s/\cosh t\ge2s/\cosh5$.
Substitution into Eq.~\eqref{eq:rate-integral} yields
\[
 Q^{(1)}(\cN_\theta)\ge I_c(\rho_\eta,\cN_\theta)
 =\mathcal E_u(\theta,\eta a)
 \ge\frac{4}{(\ln2)\cosh5}\,\frac{|\sin(d\theta)|}{d^3},
\]
as required for the lower bound in Theorem~\ref{thm:rate}.

\Needspace{15\baselineskip}
\section{The entropy bound with a reference system}
\label{app:entropy}

Fix a finite reference system $F$ and a state $\rho_{AF}$. To prove
Eq.~\eqref{eq:side-entropy}, we show that there is a probability measure
$\nu$ on the circle, possibly dependent on $\rho_{AF}$ but independent
of $\theta$, such that
\begin{equation}
 S(BF)-S(EF)=\int\mathcal E_1(\theta,\gamma)\,\mathrm d\nu(\gamma).
 \label{eq:average}
\end{equation}
A uniform bound on the scalar entropy difference in
Eq.~\eqref{eq:rate-entropy} at $u=1$ will then apply to every
input and reference system.

Equation~\eqref{eq:average} represents the entropy difference directly,
without decomposing the output states. In particular, the angles in
the integral need not correspond to attainable inputs in
Appendix~\ref{app:lower}. At $u=1$ the only attainable points of the
polygon are its vertices, all giving zero coherent information.

\subsection{Comparing the two ports by reversing the phase}

We keep $\rho_{AF}$ fixed and express both entropies through one
function of the environment phase. Let
$\sigma_\theta=(\cN_\theta\otimes\operatorname{id}_F)(\rho_{AF})$
be the state on $BF$ and write $h(\theta)=-\Tr(\sigma_\theta\ln\sigma_\theta)$
for its entropy in natural units. By Eqs.~\eqref{eq:sum-difference}
and~\eqref{eq:phasepure}, the channel isometry is
\begin{equation}
 W_\theta|x\rangle
 =\frac{|x,x\rangle+e^{i\theta}|x+1,x-1\rangle}{\sqrt2}.
 \label{eq:phase-iso}
\end{equation}
Shifting the phase by $2\pi/d$ acts by local unitaries on the outputs,
while reversing it exchanges the two ports up to local shifts. Indeed,
\begin{equation}
 \begin{aligned}
 W_{\theta+2\pi/d}&=(Z^{1/2}\otimes Z^{-1/2})W_\theta,\\
 (X\otimes X^{-1})F_{BE}W_\theta&=e^{i\theta}W_{-\theta}.
 \end{aligned}
 \label{eq:phase-sym}
\end{equation}
In the first identity the output labels differ by $0$ and $2$ in
the two branches, respectively, with $1/2$ interpreted in $\mathbb F_d$.
In the second, the swap followed by the shifts interchanges the branches.
Let $\rho_{EF}(\theta)$ be the state on $EF$. Applying the second
identity to $\rho_{AF}$ and tracing out the second output gives,
after identifying $B$ with $E$,
\[
 \sigma_{-\theta}=(X\otimes I_F)\rho_{EF}(\theta)(X^\dagger\otimes I_F).
\]
For the Fourier-diagonal inputs of Appendix~\ref{app:lower}, both outputs
commute with $X$, so $\cN_\theta^c(\rho)=\cN_{-\theta}(\rho)$.
For arbitrary $\rho_{AF}$, Eq.~\eqref{eq:phase-sym} and unitary
invariance of entropy give
\begin{equation}
 h(\theta+2\pi/d)=h(\theta),\qquad
 h(\theta)-h(-\theta)=(\ln2)[S(BF)-S(EF)].
 \label{eq:h-symm}
\end{equation}

\Needspace{14\baselineskip}
\subsection{From two amplitudes to two Hermitian matrices}

To express $h(\theta)$ as a scalar integral for all $\theta$ at once,
we use a trace formula of Hein\"avaara~\cite{Heinavaara} for real linear
combinations of two fixed Hermitian matrices. Expanding the output
$\sigma_\theta=A_0+A_1\cos\theta+A_2\sin\theta$ generally requires three
matrix coefficients. The isometry in Eq.~\eqref{eq:phase-iso}, however,
contains only two amplitudes. We therefore return to the pure state
before taking the partial trace.

Choose a purification $|\Omega\rangle_{AFR}$ of $\rho_{AF}$ independent
of $\theta$. In fixed orthonormal bases on $BF$ and $ER$, write
\[
 (W_\theta\otimes I_{FR})|\Omega\rangle_{AFR}
 =\sum_{i,j}(M_\theta)_{ij}|i\rangle_{BF}|j\rangle_{ER}.
\]
Then $\sigma_\theta=M_\theta M_\theta^\dagger$ and
$M_\theta=L_0+e^{i\theta}L_1$ for fixed matrices $L_0,L_1$.
Removing a global phase gives the real linear combination
\[
 D_\theta=e^{-i\theta/2}M_\theta
 =(L_0+L_1)\cos(\theta/2)+i(L_1-L_0)\sin(\theta/2)
\]
without changing $D_\theta D_\theta^\dagger=\sigma_\theta$.
The coefficients may be rectangular. To make them Hermitian, apply
the real-linear map
\[
 \mathcal D(M)=\begin{pmatrix}0&M\\ M^\dagger&0\end{pmatrix},
 \qquad
 C(\theta)=\mathcal D(D_\theta)
 =C_1\cos(\theta/2)+C_2\sin(\theta/2),
\]
where $C_1=\mathcal D(L_0+L_1)$ and
$C_2=\mathcal D\bigl(i(L_1-L_0)\bigr)$.

Since $C(\theta)^2=\sigma_\theta\oplus D_\theta^\dagger D_\theta$,
each nonzero eigenvalue of $\sigma_\theta$ occurs twice in
$C(\theta)^2$, counting multiplicities. Thus for $g(t)=-t^2\ln(t^2)$
with $g(0)=0$ we have
\begin{equation}
 \Tr C(\theta)^2=2,\qquad
 \Tr g(C(\theta))=2h(\theta).
 \label{eq:dilation}
\end{equation}

\Needspace{13\baselineskip}
\subsection{A scalar integral for the entropy difference}

If $C_1,C_2$ commute, simultaneous diagonalization evaluates
$\Tr f(xC_1+yC_2)$ by summing $f(ax+by)$ over joint eigenvalues
$(a,b)$. For general Hermitian matrices, Hein\"avaara's formula gives
a scalar integral after a fixed transform of $f$.
Schmitt~\cite{Schmitt} used this formula to represent quantum relative
entropy.

By Ref.~\cite[preprint, Theorem~1.4, Eq.~(3)]{Heinavaara}, there is
a positive measure $\mu$ on $\mathbb R^2$ such that
\begin{equation}
 \begin{aligned}
 \Tr\big[(\mathcal Hf)(xC_1+yC_2)\big]
 &=\int_{\mathbb R^2} f(ax+by)\,\mathrm d\mu(a,b),\\
 (\mathcal Hf)(s)&=\int_0^1\frac{1-t}{t}f(st)\,\mathrm dt
 \end{aligned}
 \label{eq:trace-measure}
\end{equation}
for all real $x,y$ and measurable $f$ with $f(0)=0$ and $f(t)/t$
locally absolutely integrable. The measure depends only on $C_1,C_2$,
so the same $\mu$ works for every phase and both traces in
Eq.~\eqref{eq:dilation}.

We use $f_0(t)=t^2$ to normalize the weights and $g$ to compute the
entropy difference. Both functions and $|g|$ satisfy the integrability
condition, since $|g(t)/t|=2|t|\,\big|\ln|t|\big|$ is integrable near
zero. The transform preserves the span of $f_0$ and $g$. Indeed,
$g(st)=t^2g(s)-s^2t^2\ln(t^2)$ gives
\[
 (\mathcal H f_0)(s)=\frac{s^2}{6},\qquad
 (\mathcal H g)(s)=\frac{g(s)}6+\kappa_0 s^2,\qquad
 \kappa_0=-\int_0^1(t-t^2)\ln(t^2)\,\mathrm dt.
\]
By Eq.~\eqref{eq:dilation},
$\Tr[(\mathcal H g)(C(\theta))]=h(\theta)/3+2\kappa_0$.
The constant correction cancels when we subtract the value at $-\theta$.

Set $(x,y)=(\cos(\theta/2),\sin(\theta/2))$ and write
$(a,b)=\ell(\cos\alpha,\sin\alpha)$ with $\ell\ge0$. The scalar
argument in Eq.~\eqref{eq:trace-measure} becomes
$t_\theta=ax+by=\ell\cos(\theta/2-\alpha)$. Applying the trace
formula to $f_0$ and $g$ and using Eq.~\eqref{eq:dilation} gives
\begin{equation}
 3\int t_\theta^2\,\mathrm d\mu=1,\qquad
 h(\theta)-h(-\theta)
 =3\int\big[g(t_\theta)-g(t_{-\theta})\big]\,\mathrm d\mu.
 \label{eq:measure-moments}
\end{equation}

\Needspace{13\baselineskip}
\subsection{How phase averaging recovers the cosine distributions}

To recover the $d$ equally spaced samples in Eq.~\eqref{eq:phase-spectra},
average Eq.~\eqref{eq:measure-moments} over
$\theta_j=\theta+2\pi j/d$, $0\le j<d$. Both entropies remain
unchanged by Eq.~\eqref{eq:h-symm}. Within the sum, the negative
phases $-\theta_j$ can be relabeled as $-\theta+2\pi j/d$, since
$t_\theta^2$ and $g(t_\theta)$ are $2\pi$-periodic.

For fixed $(a,b)$ and either sign, the double-angle identity gives
\[
 t_{\pm\theta+2\pi j/d}^2
 =\frac{\ell^2}{2}\big[1+\cos(\pm\theta-2\alpha+2\pi j/d)\big]
 =w p_j^{(1)}(\pm\theta-2\alpha),\qquad w=\frac{d\ell^2}{2}.
\]
The equal coefficients of the constant and cosine terms explain
why $u=1$. Since the probabilities sum to one, the average of the
squares is $w/d=\ell^2/2$. The first identity in
Eq.~\eqref{eq:measure-moments} thus gives
$\int(3\ell^2/2)\,\mathrm d\mu=1$.

For $\ell>0$ write $p_j^\pm=p_j^{(1)}(\pm\theta-2\alpha)$.
In the difference of the two sums of $-wp_j^\pm\ln(wp_j^\pm)$,
the terms involving $\ln w$ cancel pointwise. Consequently,
\[
 \begin{aligned}
 \frac1d\sum_{j=0}^{d-1}\big[g(t_{\theta_j})-g(t_{-\theta_j})\big]
 &=\frac{w}{d}\sum_j\big[p_j^-\ln p_j^- -p_j^+\ln p_j^+\big]\\
 &=\frac{\ell^2}{2}(\ln2)\mathcal E_1(\theta,2\alpha).
 \end{aligned}
\]
At $\ell=0$ both sides vanish. We took the difference before
integration, and absolute integrability follows from
Eq.~\eqref{eq:trace-measure} applied to $|g|$. Substituting in the
averaged Eq.~\eqref{eq:measure-moments} and using Eq.~\eqref{eq:h-symm}
now yields
\[
 S(BF)-S(EF)=\int\mathcal E_1(\theta,2\alpha)
 \,\frac{3\ell^2}{2}\,\mathrm d\mu(a,b).
\]
Taking $\nu$ to be the distribution of $\gamma=2\alpha\bmod 2\pi$
under this probability measure proves Eq.~\eqref{eq:average}.

\Needspace{14\baselineskip}
\subsection{Bounding the entropy difference uniformly in the angle}

All dependence on the input and reference in Eq.~\eqref{eq:average}
is now in $\nu$. It suffices to bound $|\mathcal E_1(\theta,\gamma)|$
uniformly in $\gamma$. In Eq.~\eqref{eq:rate-integral} set $u=1$, so
$\xi_1=0$. For $t>0$ put $x=d\theta$, $y=d\gamma$, and
$R_\pm=\cosh t+\cos(x\pm y)>0$.

The difference $R_--R_+=2\sin x\sin y$ contains the desired factor
$\sin x$. Bounding both $R_\pm$ below by $\cosh t-1$ in the mean
value estimate for the logarithm would yield a bound proportional
to $\sinh(t/d)/(\cosh t-1)$, which is not integrable at zero.
To retain both factors in the denominator, apply
$|z|\le2|\sinh(z/2)|$ to $z=\ln(R_-/R_+)$. This gives
\[
 \left|\ln\frac{R_-}{R_+}\right|
 \le\frac{|R_--R_+|}{\sqrt{R_-R_+}}
 =\frac{2|\sin x\sin y|}{\sqrt{R_-R_+}}.
\]
Completing the square isolates the factor needed to cancel $|\sin y|$,
\[
 R_-R_+=(\cosh t+\cos x\cos y)^2-\sin^2x\sin^2y
       =(\cosh t\cos y+\cos x)^2+\sinh^2t\,\sin^2y.
\]
Hence $|\ln(R_-/R_+)|\le2|\sin(d\theta)|/\sinh t$. The bound also
holds for $\sin y=0$, when the logarithm vanishes.

By convexity, $\sinh(t/d)\le(3/d)\sinh(t/3)$ for $d\ge3$. Thus
Eq.~\eqref{eq:rate-integral} yields
\[
 |\mathcal E_1(\theta,\gamma)|
 \le\frac{2|\sin(d\theta)|}{d^2\ln2}
   \int_0^\infty\frac{\sinh(t/d)}{\sinh t}\,\mathrm dt
 \le C\,\frac{|\sin(d\theta)|}{d^3},\qquad
 C=\frac6{\ln2}\int_0^\infty\frac{\sinh(t/3)}{\sinh t}\,\mathrm dt.
\]
The last integrand tends to $1/3$ at zero and is $O(e^{-2t/3})$ at
infinity, so $C$ is finite. Averaging the bound in Eq.~\eqref{eq:average}
proves Eq.~\eqref{eq:side-entropy} for every $\rho_{AF}$ and completes
the upper bound in Theorem~\ref{thm:rate}.

\clearpage
\phantomsection
\pdfbookmark[1]{References}{biblio}
\end{document}